\documentclass{article}\usepackage[]{graphicx}\usepackage[]{xcolor}
\makeatletter
\def\maxwidth{ %
  \ifdim\Gin@nat@width>\linewidth
	\linewidth
  \else
	\Gin@nat@width
  \fi 
} 
\makeatother
\usepackage{subcaption} 
\definecolor{fgcolor}{rgb}{0.345, 0.345, 0.345}

\usepackage{framed} 
\makeatletter 
 {\par\unskip\endMakeFramed%
 \at@end@of@kframe}
\makeatother

\definecolor{shadecolor}{rgb}{.97, .97, .97}
\definecolor{messagecolor}{rgb}{0, 0, 0}
\definecolor{warningcolor}{rgb}{1, 0, 1}
\definecolor{errorcolor}{rgb}{1, 0, 0}

\usepackage{alltt}

\usepackage{graphicx,amsmath,amsthm,amssymb,bm,natbib}

\newtheorem{theorem}{Theorem}
\newtheorem{corollary}[theorem]{Corollary}
\newtheorem{lemma}[theorem]{Lemma}
\newtheorem{remark}[theorem]{Remark}
\newtheorem{proposition}{Proposition}
\theoremstyle{definition}

\usepackage{amssymb,color}

\definecolor{c20}{rgb}{0.,0.7,0.}
\definecolor{c30}{rgb}{0.0,0.45,0.9}
\definecolor{c40}{rgb}{0.9,0.35,0.0}
\definecolor{c50}{rgb}{0,0,0.0}

\def\th{\theta} 

\newcommand{\kb}[1]{\mathbf{#1}}

\newcommand{\kbm}[1]{\boldsymbol{#1}}
\newcommand{\vnorm}[1]{\left|\!\left|#1\right|\!\right|}

\def \R {\mathbb{R}}

\def \X {\kb{X}}
\def \X {\mathbf{X}} 
\def \I {\kb{I}}

\def \th {\theta}

\def \b {\beta}
\def \l {\lambda}
\def \O {\kb{O}}

\def \r {\kb{R}}
\def \U {\kb{U}}
\def \SO {\mathcal{SO}} 
\def \Or \mathcal{O}

\def \A {\kb{A}}
\def \T {{ \mathrm{\scriptscriptstyle T} }}
\def \Pf {\kb{P}}
\def \cR {\mathcal{R}}
\def \bmu {\bm{\mu}}
\def \bSigma {\bm{\Sigma}}
\def \bphi {\bm{\phi}}
\def \btheta {\bm{\theta}}
\def \bPhi {\bm{\Phi}}

\IfFileExists{upquote.sty}{\usepackage{upquote}}{}
\begin{document}

\title{An application of the holonomic gradient method for a model in 3-D shape analysis}


 
	\author{Alfred Kume\footnote{EMP, University of Kent, UK. email: a.kume@kent.ac.uk}, Tomonari Sei\footnote{The University of Tokyo, Japan, email : sei@mist.i.u-tokyo.ac.jp}
\ and Andrew T. A. Wood\footnote{Research School of Finance, Actuarial Studies \& Statistics, Australian National University, Australia. email: andrew.wood@anu.edu.au}}
\maketitle 
\begin{abstract}
	We study inference for a matrix-normal model $X\sim N_{k\times m}(\mu,I_m\otimes\Sigma)$ under shape decomposition $X=s \r \Delta \O$. We derive the density of the “shape variables” $\Delta\O$ and the conditional distribution of $s ,\r$. 	Our main results extend similar expressions of \cite{Drydenb} for the size-and-shape likelihood (Theorem 1) and the conditional expectations (Theorem 2). The evaluation of the respective quantities is carried out by the holonomic gradient method (HGM) which utilises the differential structure of the likelihood function. In particular we derive the Pfaffian system for the gradient of the log-likelihood function and show that it has rank 8. As a result, we establish the MLE inference via EM for the shape analysis in 3D.  The iterative steps derived are shown to generate closed form expressions connecting quantities of interest with some simpler terms that do not depend on the number of landmarks. The numerical results demonstrate the superior performance of HGM in this context.
	This is the first consistent estimator of the parameters in the pure shape model. It offers a noticeable improvement over existing procrustes methods. The corresponding MLE tests are shown to have a superior performance over the widely used procrustes mean estimates for 3D landmark based shape analysis.
\end{abstract}

\noindent{\it Keywords}: Bingham distributions, directional statistics, holonomic functions.

\section{Introduction}

Inference in shape analysis is related to problems where the invariance of rotations and locations (and possibly scaling) of data objects is required. Many generative models based on normally distributed matrices have been widely adopted in the literature, but the corresponding maximum likelihood estimators are not available for a range of models. This is due to the fact that the likelihood functions are  generally intractable since the functional expressions involve zonal polynomials which are defining the Hypergeometric functions of matrix argument (see e.g 
\cite{GM92} 
and 
\cite{DODGEM}). The main applications of such models are in image, bioinformatics and morphometrics. In particular for a model motivated by applications in bioinformatics \cite{GM} study a related problem in the size-and-shape space using Bayesian methods. The basic assumptions of most of the shape models used in this area are based on the most commonly used multivariate distributions of the coordinates of a finite entity of landmark points.

Assume that the number of not-all-coincident landmarks under study is $k+1$ with coordinates given by a $m\times (k+1)$ matrix
\[
\kb{X}^\dag=\left(
\begin{array}{cccc}
	x^{\dag}_{1,1} & x^{\dag}_{1,2}& \cdots& x^{\dag}_{1,k+1} \\
	x^{\dag}_{2,1} & x^{\dag}_{2,2}& \cdots& x^{\dag}_{2,k+1} \\
	\cdots & \cdots& \cdots& \cdots \\
	x^{\dag}_{m,1} & x^{\dag}_{m,2}& \cdots& x^{\dag}_{m,k+1} \\
\end{array}
\right)
\]
and this matrix follows a matrix normal distribution with some mean and covariance parameters $\bmu^\dag$ and $\bSigma^\dag$.
In statistical shape analysis, it is of interest to study an iid sample of such
configurations: $\X^{\dag}_1, \cdots,\X^{\dag}_n$ generated by this distribution and observed after each one of those is randomly re-scaled, rotated and
translated see ~\cite{DM}. In other words, our observed data consists of
elements
\begin{equation}
	s_i \kb{R}_i (\kb{X}_i^{\dag}+\kb{1}_{k+1}\otimes \kb{t}_i^\T)
	\label{eqn:nuis:para:shape}
\end{equation}
where $s_i>0$ is a re-scaling factor, $\kb{R}_i$ is an element from $\SO(m)$,
the group of rotations in $\R^m$ and $\kb{1}_{k+1}\otimes \kb{t}_i^\T$ with $\kb{1}_{k+1}$, a
$k+1$-vector of ones and $\otimes$ the Kronecker product, represents the translation
effect by a vector $t_i$ in $\R^m$. Considering $s_i$, $\kb{t}_i$ and $\kb{R}_i$ as
(unknown) nuisance parameters, the statistical inference based on the underlying distribution
$\mathcal{N}_{m(k+1)}(\bmu^\dag,\bSigma^\dag)$ needs to be invariant to location, rotation and scaling for each observed
element $s_i(\kb{X}_i^{\dag}+\kb{1}_{k}\otimes \kb{t}_i)\kb{R}_i$. In other words, the inference is based on the observed shapes of the configurations $\kb{X}_i^{\dag}$ generated from $\mathcal{N}_{m(k+1)}(\bmu^\dag,\bSigma^\dag)$.

\begin{figure}[ht]\centering
\begin{minipage}[t]{0.49\textwidth}
\centering
		\IfFileExists{step0_raw.png}{\includegraphics[width=\textwidth]{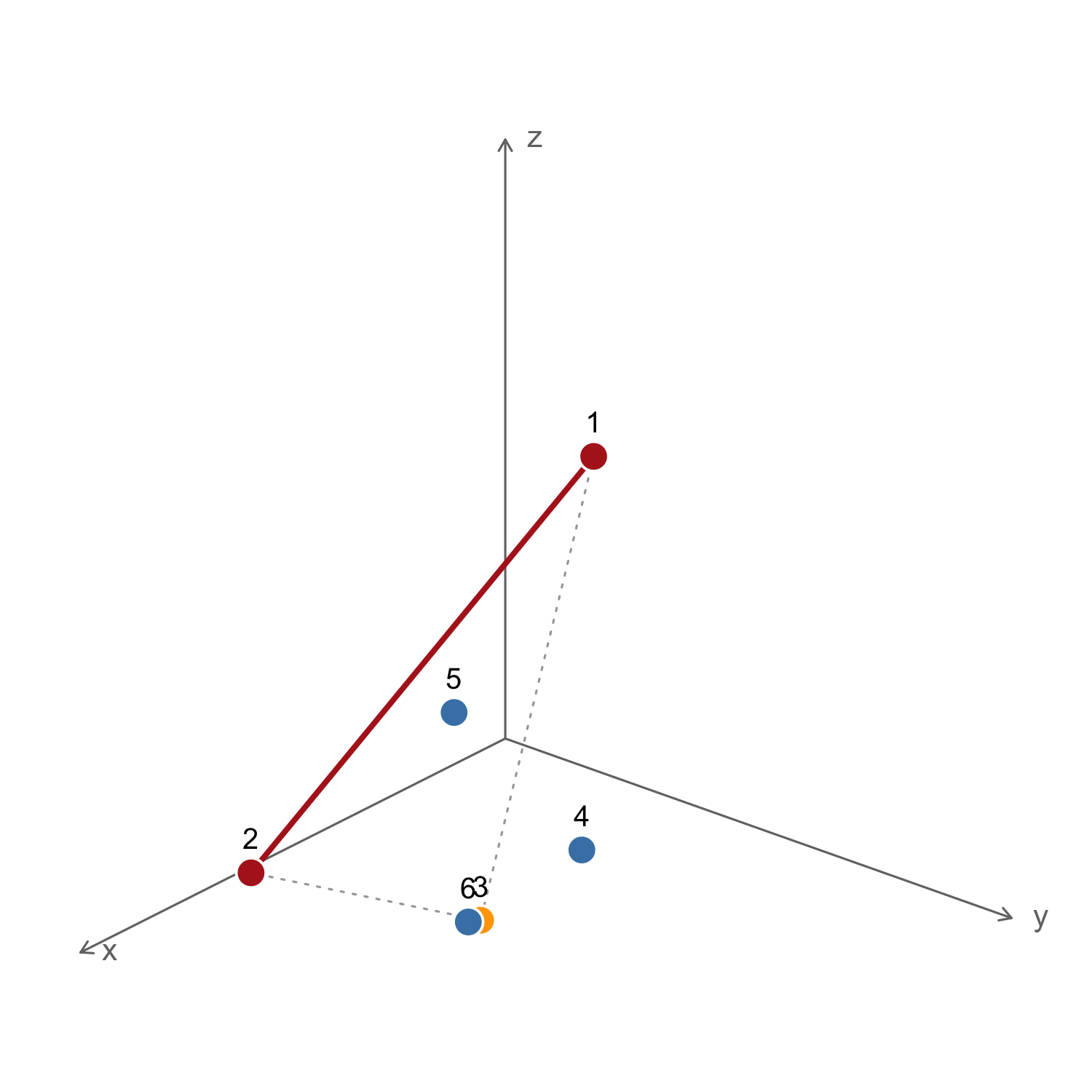}}{\fbox{\parbox[c][0.24\textheight][c]{0.95\textwidth}{\centering Missing file: step0\_raw.png}}}
    \caption{Raw configuration of $k=6$ landmarks in $\mathbb{R}^3$.}
    \label{fig:reg-raw}
  \end{minipage}\hfill
  \begin{minipage}[t]{0.49\textwidth}
		\IfFileExists{step1_translated.png}{\includegraphics[width=\textwidth]{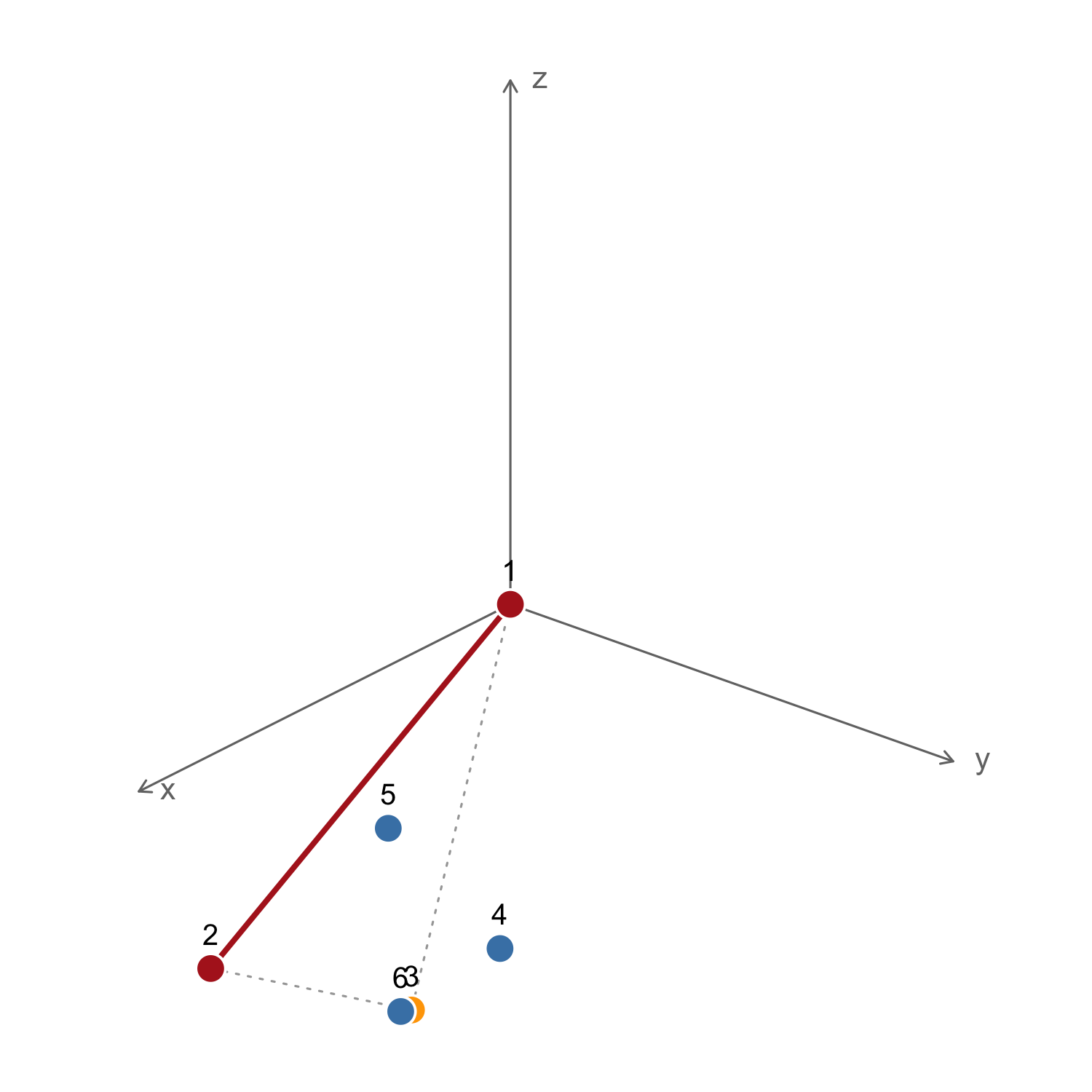}}{\fbox{\parbox[c][0.24\textheight][c]{1.95\textwidth}{\centering Missing file: step1\_translated.png}}}
    \caption{Translated so that $p_1$ lies at the origin.}
    \label{fig:reg-translated}
  \end{minipage}
\end{figure}

\begin{figure}[ht]\centering
  \begin{minipage}[t]{0.45\textwidth}
		\IfFileExists{step2_rotated.png}{\includegraphics[width=\textwidth]{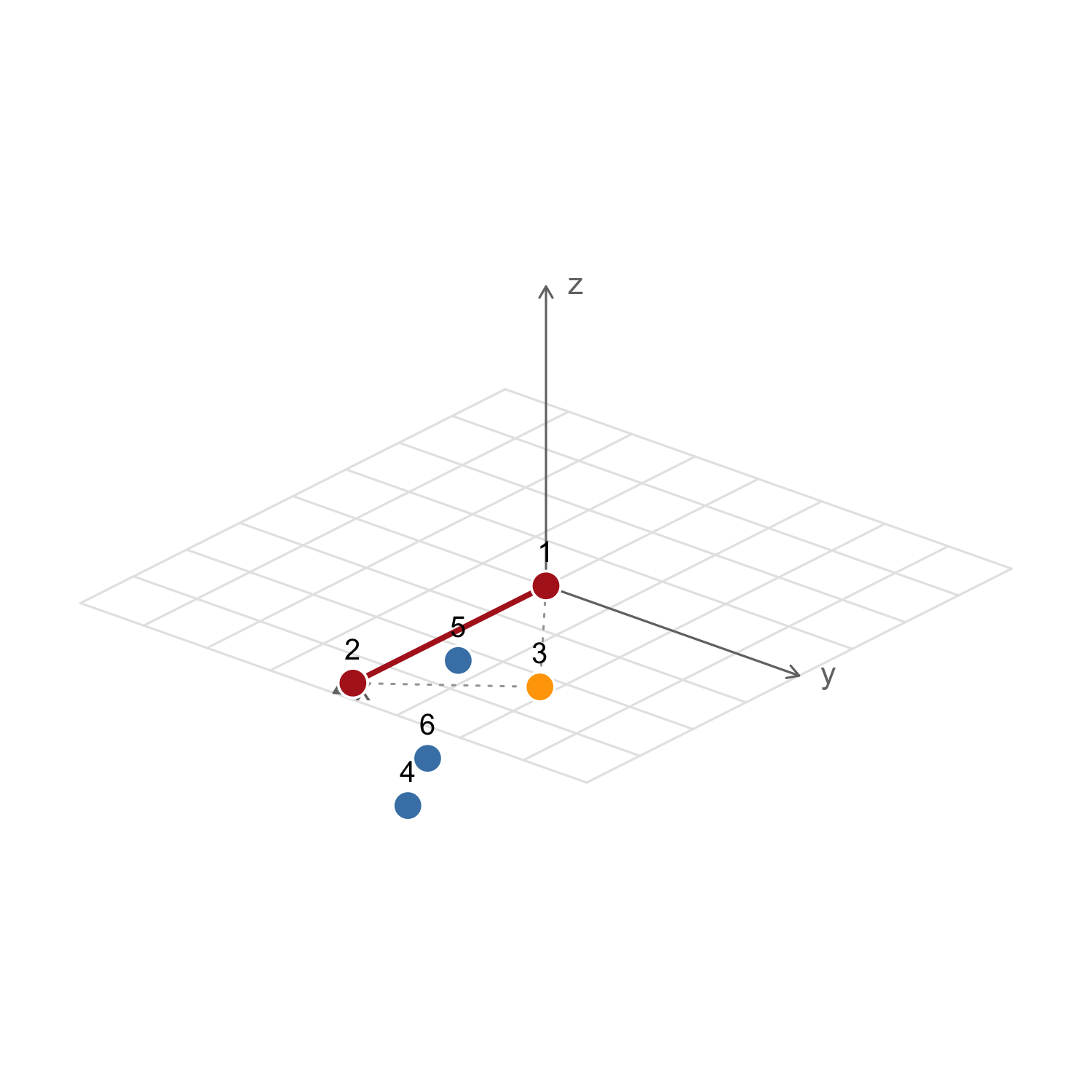}}{\fbox{\parbox[c][0.24\textheight][c]{0.95\textwidth}{\centering Missing file: step2\_rotated.png}}}
    \caption{Rotated so that $p_1,p_2,p_3$ span the $xy$-plane, with
             $p_2$ on the positive $x$-axis.}
    \label{fig:reg-rotated}
  \end{minipage}\hfill 
  \begin{minipage}[t]{0.45\textwidth}
		\IfFileExists{step3_scaled.png}{\includegraphics[width=\textwidth]{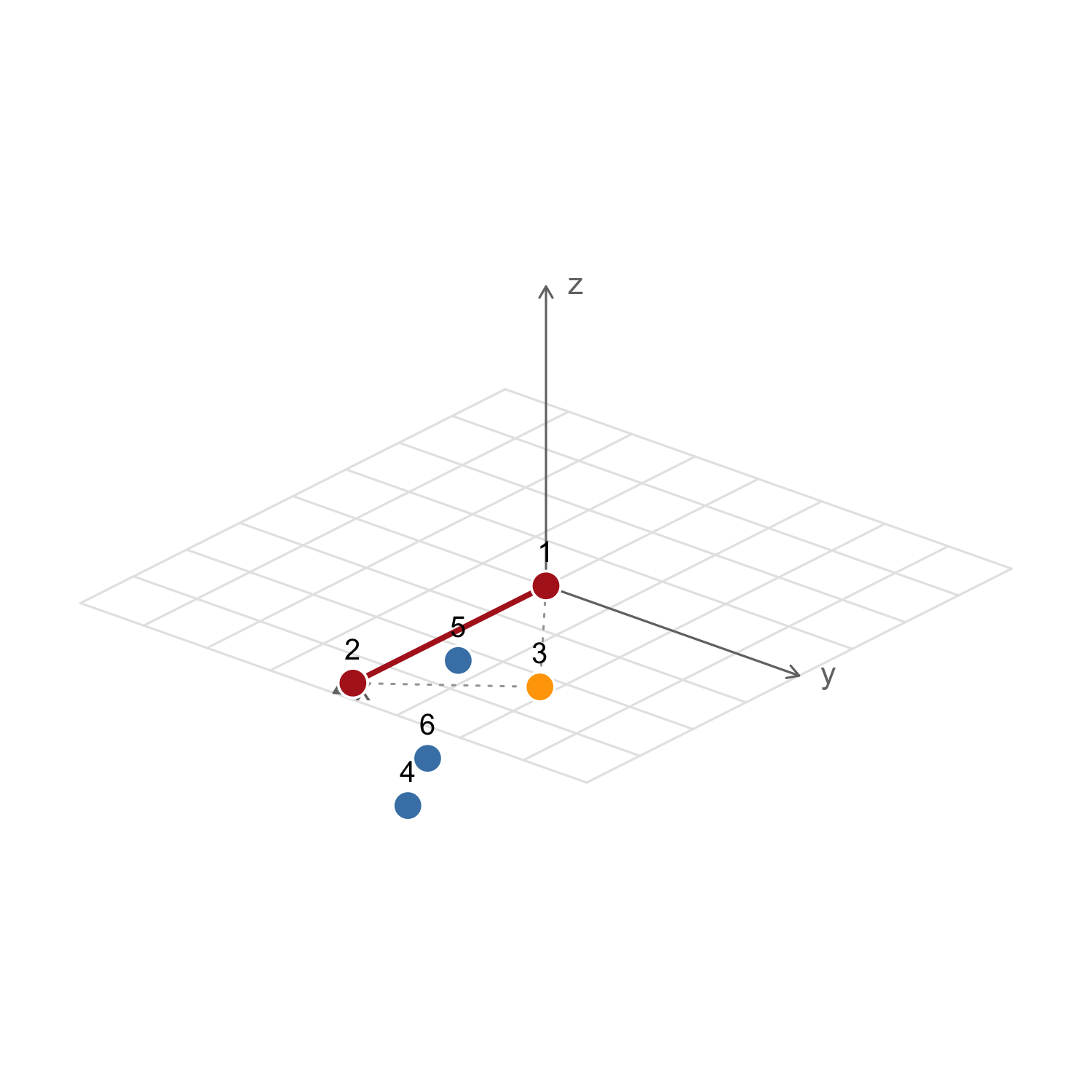}}{\fbox{\parbox[c][0.24\textheight][c]{0.95\textwidth}{\centering Missing file: step3\_scaled.png}}}
    \caption{Scaled so that the baseline $\|p_2-p_1\|=1$, leaves $3k-7=11$ free shape coordinates.}
    \label{fig:reg-scaled}
  \end{minipage}
\end{figure}

Note that there are in principle (infinitely) many ways to obtain shape coordinates that uniquely represent the shape after filtering out the translation, rotation and scaling effects. 
In Figures~\ref{fig:reg-raw}-\ref{fig:reg-scaled} we illustrate this process for a configuration of $k=6$ landmarks in $\mathbb{R}^3$ and some chosen steps for obtaining  shape variables. For example one can filter out translation by assuming the first landmark point to the origin, namely subtracting the coordinates of the first column from those of the rest for each $\kb{X}_i^{\dag}$ (see Figure~\ref{fig:reg-translated}). On the resulting set of coordinates with first column zero (which can be ignored to generate matrix of remaining columns called preshape),  one can standardise on rotation by rotating $\kb{X}_i^{\dag}$ so that a set of the first $m+1$ points coincide with a particular plane while the second point to align to a fixed axis there see Figure~\ref{fig:reg-rotated}. For example, if such plane is determined orthogonal to some axis say z-axis in $m=3$ or y-axis in $m=2$ the resulting coordinates after standardising for size generate similar to the Bookstein coordinates.  In fact one such choice is applied in \cite{GM92} by using the Bartlett composition leading to an alignment so that the first $m$ columns of preshape lead to an upper triangular alignment. Scale invariance can also be adjusted to rescale the coordinates to have Euclidean norm equal to 1. In our choice in Figures~\ref{fig:reg-scaled} we rescale the coordinates so that the distance between the first two points is equal to 1. The resulting shape variables are invariant to translation, rotation and scale.

Such appropriate standardisation is a simple problem, with many subjective choices however one cannot apply standard multivariate statistics theory on them. 
The resulting transformations in producing these final coordinates are non linear, the standardised coordinates cannot be used to estimate the means and covariance parameters $\bmu^\dag$ and $\bSigma^\dag$ via standard multivariate normal theory. 
This is essentially an inference problem based on the (lower dimensional and non-linearly transformed Gaussian) observed shapes 
generated from $\mathcal{N}_{m(k+1)}(\bmu^\dag,\bSigma^\dag)$. If scale invariance is not required i.e. ($s_i$ known), then the inference is based on the observed size-and-shape of the configurations $\kb{X}_i^{\dag}$ generated from $\mathcal{N}_{m(k+1)}(\bmu^\dag,\bSigma^\dag)$.
In order to perform inference for the respective parameters like the shape of $\bmu^\dag$ (not the full coordinates), the likelihood function of the observed shapes needs to be derived. We need to express this is terms of some choice for shape coordinates of observations after some appropriate standardisation. 

  \vspace{1em}

In the following we will apply a choice of coordinates for our task which is based on the singular value decomposition of $\kb{X}_i^{\dag}$ as in \eqref{eqn:svd:orth} after filtering out the translation by left multiplying $\kb{X}_i^{\dag}$ by a matrix $\kb{K}$ of order $(k)\times (k+1)$. For the purpose of the MLE inference in the shape space, the choice of coordinates is not important as long as the resulting inference is invariant to any translation, rotation and scaling effects.

While the induced shape distributions (on any choice of coordinates) are well understood in terms of some related expressions in terms of multivariate hypergeometric functions or zonal polynomials (see Goodall and Mardia in \cite{GM92} and Jamirez etal in \cite{DODGEM}), the inference in general is a challenging problem. For the situations when $m=2$ this problem was originally answered at some extend by papers studying the consistency  of procrustes estimates (see e.g. Kent and Mardia \cite{KM97} and Le in \cite{HL98}) for the models where $\bSigma^\dag=\sigma_2 \I_{m(k+1)}$. However in $m=2$, planar shapes case, and even for a more general correlation between landmarks,  \cite{KW10} successfully adopted the EM algorithm to obtain consistent estimates of both the mean and covariance matrix simultaneously. The key ingredients for these steps required the differential structure of the likelihood function which for the full planar shapes $m=2$,  are expressed in terms of the Hermite polynomials (full shape~\cite{KW10}) and the modified Bessel functions of the first kind(size-and-shape~\cite{Drydenb}). The resulting algorithm in fact addresses the bias correction term for the procrustes mean estimator. 

In the case when size invariance is not required, the likelihood function of the observed shapes can be derived by integrating out only the translation and rotation effects from the original distribution $\mathcal{N}_{m(k+1)}(\bmu^\dag,\bSigma^\dag)$, and this is essentially a problem of inference in the size-and-shape space. This is the focus in the 	reported work of \cite{Drydenb} applied to both $m=2$ and $m=3$ case whereby the likelihood function and resulting inference is developed for a very general class of regression shape models. The approach is based on using the log-derivatives of the modified Bessel functions of the first kind for $m=2$ case and similarly on the efficient evaluation of the normalizing constant for the Fisher distribution on $\SO(3)$ for $m=3$ case. The authors address the bias correction for the Procrustes mean shape estimator in 3D shape models using maximum likelihood principles. In particular, they utilise the result of \cite{wood1993} to show that the bias can be corrected using the gradient of the log normalizing constant depending on 3 dimensional diagonal matrix $\bPhi=diag(\bphi)$ 
$$
\mathcal{C}(\btheta)= \int_{\SO(3)} e^{\mathrm{tr}(\bPhi \r)} d\r=\frac{1}{2}\int_{v^\T v=1} e^{v^\T diag(\btheta)  v } dv
$$
$d\r$ and $dv$ being the respective Haar measures on $\SO(3)$ and the unit sphere in $\R^4$ and
where the four-dimensional vector $\btheta$ is generated from three-dimensional $\bphi$ as:
\begin{equation}
\btheta=\kb{T}^\T \bphi \quad \text{with}\quad
	\kb{T}=\begin{pmatrix}
1 & -1 & -1 &  1 \\
-1 &  1 & -1 &  1 \\
-1 & -1 &  1 &  1
\end{pmatrix}	
\label{Tmatrix}
\end{equation}

Specifically, the authors in~\cite{Drydenb} use the following expression for the bias correction term:
\[
\nabla_{\bPhi} \log \mathcal{C}(\btheta) 
= \kb{T} \nabla_{\btheta} \log \mathcal{C}(\btheta)=
\begin{pmatrix}
1 - \frac{2}{\mathcal{C}(\btheta)} \frac{\partial \mathcal{C}(\btheta)}{\partial \theta_1} - \frac{2}{\mathcal{C}(\btheta)} \frac{\partial \mathcal{C}(\btheta)}{\partial \theta_4} \\
1 - \frac{2}{\mathcal{C}(\btheta)} \frac{\partial \mathcal{C}(\btheta)}{\partial \theta_2} - \frac{2}{\mathcal{C}(\btheta)} \frac{\partial \mathcal{C}(\btheta)}{\partial \theta_4} \\
1 - \frac{2}{\mathcal{C}(\btheta)} \frac{\partial \mathcal{C}(\btheta)}{\partial \theta_3} - \frac{2}{\mathcal{C}(\btheta)} \frac{\partial \mathcal{C}(\btheta)}{\partial \theta_4}
\end{pmatrix}. 
\]
These partial derivatives can be efficiently computed using the holonomic gradient method, but due to noticeably superior numerical efficiency the saddlepoint approximations is the preferred choice(see \cite{KW05}).

In this paper, however, we address the remaining problem of pure shape invariance i.e. we consider the scale invariance which in principle alters the likelihood terms and relevant inference by considering the gradient bias correction on a integrated version of $\mathcal{C}(\btheta)$.  Namely, we provide the first consistent shape of the means  estimator in 3D lamdmark case by evaluating: 
\begin{equation}
\nabla_{\bPhi} \log \mathcal{C}^\alpha(\btheta) 
= \kb{T}\nabla_{\btheta} \log \mathcal{C}^\alpha(\btheta)\quad \text{where} \quad \mathcal{C}^\alpha(\btheta)=\int_{\R^+ \times \SO(m)} s^\alpha e^{-s^2/2} e^{s \text{tr}(\bPhi \r)} d\r\, ds.
\label{Key:eqn}
\end{equation}

As the saddlepoint approximations are not suitable for the computation of the integrated version of $\mathcal{C}(\btheta)$, we resort to the holonomic gradient method  (HGM) which is a powerful tool for computing the gradients of multivariate hypergeometric functions and their integrals. The HGM is based on the theory of holonomic functions, which are solutions to linear differential equations with polynomial coefficients. This method allows us to compute the gradients efficiently and accurately, and its numerical complexity is not affected by the number of landmarks as shown later. 

The paper is organized as follows: 
In Section~2 we formulate the estimation problem for high-dimensional landmark data through an explicit choice of shape coordinates. Two theorems establish parameter estimation via the EM algorithm in terms of the gradient in \eqref{Key:eqn}; we also discuss the uniqueness of the MLE in the isotropic model and an extension to regression with shape response. In Section~3 we describe the holonomic gradient method for $\mathcal{C}^\alpha$: we construct the Pfaffian matrices, derive a recursion that expresses the relevant terms through those for fewer landmarks (similar to the iterative identities of the gamma function), work with the log-transformed version, and give a procedure for generating good starting values. In Section~4 we present numerical evidence: a simulation study, a two-sample test for shape and size-and-shape differences, and applications to hippocampus and thoracolumbar spine data. In Section~5 we conclude with a discussion and directions for future work. Proofs are collected in the Appendix.

\section{Likelihood function and parameter estimation in shape analysis}

We filter the translation information by left multiplying $\kb{X}_i^{\dag}$ by a matrix
$\kb{K}$ of order $(k)\times (k+1)$ such that its $j$-th row is given by
\[
(-d_j,-d_j,...,-d_j,jd_j,0,...,0)
\]
where $d_j=\{j(j+1)\}^{-\frac{1}{2}}$ is repeated $j$ times. With row vectors
orthogonal, $\kb{K}$ is in fact the sub-matrix of the Helmert $(k+1) \times (k+1)$ matrix. The
coordinates of the resulting preform $\kb{X}=\kb{K}\kb{X}^{\dag}$ are called in 4.1.2 of
\cite{DM} \emph{Helmertized landmarks}, it is equivalent to standartising for location and is equivalent (modulo an affine transformation) to the process explained in Figure~\ref{fig:reg-translated} (after dropping the zero coordinates of landmark 1 there). 
If $\kb{X}$ is then standardised accordingly for rotation and/or scale 
 it leads to shape variables shape variables that we identify below.
The shape variables that we are going to work here are mainly those obtained for the cases
when $m=3$ but the ideas can follow for larger $m$ provided that $m \le k$. Based on the
singular values decomposition of the $k\times m$ matrix we will work with the following decomposition of $\kb{X}$:
\begin{equation}
	\kb{X}=\r \Delta \O \quad \r
	\in \SO(m) \quad \text{and} \quad \O\in 
	\SO(k)
	\label{eqn:svd:orth}
\end{equation}
and $\Delta$ is a diagonal matrix of dimension
$m\times k$ such that
\[
\Delta= \left(
\begin{array}{cccccc}
	\sqrt{\l_1} & 0& \cdots &0&\cdots &0\\
	0& \sqrt{\l_2} & \cdots &0&\cdots &0\\
	\cdots &\cdots&\ddots&\cdots&\cdots &0\\       
	0 & 0& \cdots &\pm \sqrt{\l_m}&\cdots &0   \\
\end{array}
\right)=\left(diag(\sqrt{\l_1},...,\pm\sqrt{\l_m}),\kb{0}_{m\times k-m}\right)
\]
where $\l_i$ are the singular values of $\kb{X}$, namely the eigenvalues of $\kb{X}\kb{X}^\T$, the sign in $\pm \sqrt{\l_m}$ is chosen so that to guarantee unique decomposition. 
As a result the product $\Delta \O$ uniquely standardises for  the location and rotation  uniquely.  In Figure~\ref{fig:reg-rotated} we show the rotation standardisation this implies that the preform will have a zero lower triangular part, again this also in a one-to-one correspondence with the  components $\Delta \O$ of $\kb{X}$ as in \eqref{eqn:svd:orth}.

Note that there is an ambiguity in signs within the product $\Delta \O$ or even the last $k-m$ rows of $\O$, and this is not a problem for our inference as  what matters here is that the  split of $\r$ and $\Delta \O$ in \eqref{eqn:svd:orth} is uniquely defined ensured even by the the ordering of $\l_i$ as decreasing in magnitude (see 1.3~in \cite{KBCL:99} and Chapter~3 in \cite{DM}). 

Assuming that $m \le k$, the decomposition of $\X=\r \Delta \O$ as in \eqref{eqn:svd:orth} where $\r \in \SO(m), \O\in
\SO(k)$ and assuming further
a decreasing order of $\l_i$, then the Lebesgue measure $d\X$ can be easily decomposed as (see Chapter 3 in \cite{Mui82} and Lemma 1 in \cite{Drydenb}):


\[
(d\X)= (d\r) (d\Delta) (d\O)= \prod_{i=1}^m \l_i^{(k-m-1)/2} \prod_{i>j}(\l_i-\l_j) \prod_{i=1}^m d\l_i (d\r) (d\O)
\]
where 
$d\r$ and $d\O$ represent the unormalised Haar measures in the respective spaces $\SO(m)$ and $\O \in \SO(k)$.

	
As we are interested here in the scale/size invariance we consider integrating out the norm variable $s=\vnorm{\X}$ then our shape variables for the inference will be adopting the size-and-shape variables with while standardising the norm $\vnorm{\Delta}=1$ as in: 
	\begin{equation}
		\X= s \r  \Delta \O \quad \vnorm{\Delta}=1, \quad \vnorm{\X}=s, \quad\r \in \SO(m)\quad \O \in \SO(k)
		\label{eqn:orth:shape}
	\end{equation} 

This decomposition in \eqref{eqn:orth:shape} with the extra size variable $s$ implies that the lebesgue measure can be expressed as
\begin{equation}
(d\X)= s^{km-1} (d s) (d \Delta) (d\r) (d\O)
\label{eqn:lebesgue:m}
\end{equation}
where 
\begin{equation}
	(d \Delta)=\prod_{i=1}^m \l_i^{(k-m-1)/2} \prod_{i>j}(\l_i-\l_j) \prod_{i=1}^m d\l_i\quad \vnorm{\Delta}=1.
	\label{eqn:dDelta}
\end{equation}

Let $\X \sim N_{k \times m}(\bmu, I_m \otimes \bSigma)$, so the full likelihood function of $\X$ is given by
\begin{equation}
f(\X=s \r  \Delta \O; \bmu, \bSigma) = (2\pi)^{-km/2} |\bSigma|^{-m/2} \exp\left\{ -\frac{1}{2} \operatorname{tr}((\X-\bmu)^\T \bSigma^{-1} (\X-\bmu)) \right\}.
\label{eq:full:lik}
\end{equation}	
hence by performing the appropriate integration, the marginal density of the shape variables $\Delta \O$ can be obtained. 
The following theorem gives the explicit expression for this density and the conditional distribution of the size $s$ and the rotation variable $\r$ given the shape component  $\Delta \O$.
\begin{theorem}
	\label{theo:main}
Suppose that $\X \sim N_{k \times m}(\bmu, I_m \otimes \bSigma)$, where $k \geq m$ and $\bSigma$ has full rank $k$. Consider the singular value decomposition $\X = s \r  \Delta \O $ as given by \eqref{eqn:orth:shape}. Then the density $f_1(\Delta\O ; \bmu, \bSigma)$ with respect to the measure $(d\Delta)(d\O)$ 
is given by
\begin{equation}
  f_1(\O \Delta; \bmu, \bSigma) = D(\Delta) \mathcal{C}_{\alpha} (\xi, \A) (2\pi)^{-km/2} |\bSigma|^{-m/2} \exp\left\{  -\frac{(\bmu^\T \bSigma^{-1} \bmu)}{2} \right\},
  \label{eqn:f1}
\end{equation}
 where $\alpha=km-1$, $D(\Delta)$ is defined in \eqref{eqn:dDelta}, 
$\xi=\operatorname{tr}(\Delta \O^\T \bSigma^{-1} \O \Delta)$, $\A = \bmu^\T \bSigma^{-1} \O \Delta$ is an $m \times m$ matrix, and $\mathcal{C}_\alpha(\xi, \A)$ is defined by
\begin{equation}
  \mathcal{C}_\alpha(\xi, \A) = \int_{\R^+ \times \SO(m)}      s^\alpha  \exp\left\{ -\frac{s^2}{2}\xi   +s\operatorname{tr}(\r \A^\T) \right\} (d\r) (d s)
  \label{eqn:Calpha}.
\end{equation}
Moreover, the conditional distribution of $(s, \r)$ given $\O \Delta$ has density $f_2(s,\r|\xi, \A)$ with respect to 
$ds\times (d\r)$ on $\R^{+}\times \SO(m)$ is given by
\begin{equation}
  f_2(s,\r|\xi, \A) = \frac{s^{\alpha}}{\mathcal{C}_{\alpha}(\xi, \A)}  \exp\left\{ -\frac{s^2}{2}\xi   +s\operatorname{tr}(\r \A^\T)\right\}.
\end{equation}
\end{theorem}
 

 
\begin{theorem}
	\label{theo:cond:exp}
	With the same conditions as the previous theorem and assuming $\A=\U_1 \bPhi \U_2$, $\tilde{\bPhi}=\bPhi/\sqrt{\xi}$,and $\alpha=km-1$, the first and second order conditional extectations of $\X$ given the shape variables $\Delta \O$ can be expressed as
\begin{align*}
E(\X|\Delta \O)&= \int_{\R^+ \times \SO(m)} s \r f_2(s,\r|\xi, \A) (d\r) (ds) \Delta \O= \U_1 diag\left(\nabla_{\bPhi} \log \mathcal{C}_\alpha(\xi, \bPhi)\right)\U_2^\T \Delta \O \\
&=\U_1 \frac{diag\left( \nabla_{\tilde{\bPhi}} \log \mathcal{C}_\alpha(1, \tilde{\bPhi})\right) }{\sqrt{\xi}} \U_2^\T \Delta \O
\end{align*}
\[E(\X^\T\X|\Delta \O)= \kappa \O^\T \Delta^2 \O\quad \kappa=\frac{1}{\xi}\left ( \alpha+1 +\sum_{i=1}^m \tilde{\bPhi}_i \nabla_{\tilde{\bPhi}_i} \!\!\!\log \mathcal{C}_\alpha(1, \tilde{\bPhi}) \right) 
\]
\end{theorem}
\begin{proof}	
See Appendix~\ref{app:proof:theo:cond:exp}.
\end{proof}

\begin{corollary}
	\label{cor:iso}
If $m=3$, $\alpha=km-1$ and defining $\tilde{\bPhi}=\bPhi/\sqrt{\xi}=diag(\bphi)
$, 
then from the definition of $\mathcal{C}^{\alpha}$ in \eqref{Key:eqn} and $\kb{T}$ as in \eqref{Tmatrix} we have that
$\mathcal{C}_\alpha(1,\tilde{\bPhi})=\mathcal{C}^{\alpha}(\btheta)$ with $\btheta=\kb{T}^\T \bphi$. 
Hence the key quantities in the Theorem above can be expressed as
\[
diag(\nabla_{\bPhi} \log \mathcal{C}_\alpha(\xi, \bPhi))=\frac{1}{\sqrt{\xi}} diag(\nabla_{\bphi} \log \mathcal{C}^{\alpha}(\kb{T}^\T \bphi))=\frac{1}{\sqrt{\xi}} diag(\kb{T}^\T \nabla_{\btheta} \log \mathcal{C}^{\alpha}(\btheta))
\]
and
\[
\kappa=\int_{\R^+ \times \SO(m)} s^2 f_2(s,\r|\xi, \A) (d\r) (ds)=\frac{1}{\xi} \frac{\mathcal{C}^{\alpha+2}(\btheta)}{\mathcal{C}^{\alpha}(\btheta)}
\]
\end{corollary}
\begin{proof}
See Appendix~\ref{app:proof:cor:iso}.

\end{proof} 

\subsection{Remarks on the uniqueness of the MLE from the isotropic model}
As the numerical algorithm proposed is performing the MLE estimation of the parameters $\kb{\bmu}$ and $\bSigma$ in the model $\X \sim N(\kb{\bmu}, \I_m \otimes \bSigma)$ based on the observed shape variables $\Delta_i \O_i$  it is worth exploring the situations where the critical point represents the unique  optimal solution. 
Note as the data are rotation invariant the MLE solution ought to be sought in the same parametric subspace. 
Namely $N(\kb{\bmu}, \I_m \otimes \bSigma)$ and $N(c \r \kb{\bmu}, \I_m \otimes c^2 \bSigma)$  with have the same likelihood for any $c\ne0$. Note that the rotation term will not affect the resulting covariance as it remains as $\I_m \otimes c^2 \bSigma
$. If more general covariance structure is assumed the identifiability issues appear. Simmilar identifiably issues appear also if we observation shape data $\Delta \O $ or shape of $\bmu$ of rank strictly less than $m$.  In practice this is a rarely useful situation as it represents a zero probability event but it is worth noting that the likelihood function is not strictly concave in the whole parameter space but only in the subspace where the solution is sought. 
In the following, we provide a sufficient condition for the local concavity of the log-likelihood function with respect to $\kbm{\mu}$ in the isotropic case. 

Due to the scale invariance one can assume that $\sigma=1$ and allow the norm of the mean be adjusted appropriately. Let $\mathcal{U}$ be some closed neighbourhood of the true mean $\kb{\bmu}$ then the likelihood function is smooth in $\mathcal{U}$ and hence the local log-concavity can be evaluated by the second order derivative of the likelihood function with respect to $\kb{\bmu}$ in the same neighbourhood $\mathcal{U}$. 
Such a neighbourhood can be identified by the space where the shape of $\kbm{\mu}=\Delta_{\mu} \O_{\mu}$ has rank $3$:
$\mathcal{U}=\left\{\kb{\bmu} \in \mathbb{R}^{m\times k} : rank(\kb{\bmu})=rank(\Delta_{\mu} \O_{\mu}) = 3\right\}
$. 
We will show that the local log-concavity of the likelihood function can be ensured if the variance of the conditional distribution of $\X$ given the shape variables $\Delta \O$ is bounded above by the identity matrix, and in fact such condition is indeed satisfied.





\begin{lemma}
	\label{lemma:concave}
If for a unique parametrisation of $\kb{\bmu}\in \mathcal{U}$ and for a set of shape observations $\{\Delta_i \O_i\}_{i=1}^n \in \mathcal{U}$ drawn from for the isotropic case where $\bSigma=\sigma^2 \I_{mk}$, the likelihood function $\log L(\kb{\bmu})$ is log-concave and the MLE solution is unique if
$n^{-1}\sum_{i=1}^{n}Var(\X_i|\Delta_i \O_i,\kb{\bmu})\le \I_{km}$,  $\kb{\bmu}\in \mathcal{U}$.
\end{lemma} 
The proof is given in Appendix~\ref{app:proof:lemma:concave}. 

Note that the expected conditional variance of $\X$ given the shape variables $\Delta \O$ is bounded above by the identity matrix.  Hence, as the sample size increases, the conditions of the lemma ensure that the log-likelihood is asymptotically log-concave and the MLE solution uniquely identifies the shape of $\kb{\bmu}$. Note that in the procrustes Frechet mean context this is analogous to the  claim that the Frechet function has a unique solution in the shape space, a highly desirable property for inference in the shape space directly as the standard central limit theorems can be inferred. We have these asymptotic results directly.

\subsection{General approach of EM for shape model $\X
\sim N(\bmu, \I_m \otimes \bSigma)$}
The Expectation-Maximization (EM) algorithm is a maximum likelihood parameter estimation
method and is originally developed by \cite{DLR77} for the cases where part of the data
can be considered to be incomplete or ``hidden". We focus on the distribution of interest for shape distributions in the $m=3$ case. Assume that $\X$ is normally
distributed as $N(\bmu, \I_m \otimes \bSigma)$ in $mk$ dimensions and denote by $f_\mathcal{N}$ the corresponding Gaussian density. Assume that the observed data from $n$ independent copies of $\X$ are given in terms of their shape components only, i.e.	
$\X_i=s_i \r_i \Delta_i \O_i 
= s_i \r_i \Delta_i \O_i$ denotes the full data, and the observed data are only the shape variables $\Delta_i \O_i$
(with $tr(\Delta_i \Delta_i^\T)=1$), the log-likelihood
function (up to a constant) is
\[
L(\kb{\bmu}, \bSigma)=\sum_{i=1}^n \log \int f_{\mathcal{N}}(\kb{X}_i=s_i \r_i \Delta_i \O_i;\kb{\bmu},\bSigma)s_i^{km-1} ds_id \r
\]

The EM algorithm provides an iterative local optimization of $L(\kb{\bmu}, \bSigma)$: given current estimates $\kb{\bmu}_{r}, \Sigma_{r}$, updated values $\kb{\bmu}_{r+1}, \Sigma_{r+1}$ are chosen to satisfy ${L}(\kb{\bmu}_{r+1}, \Sigma_{r+1})\ge
{L}(\kb{\bmu}_{r}, \Sigma_{r})$, with equality only at a local optimum. The updated values are given by
\begin{align}
	\kb{\bmu}_{r+1}= \frac{1}{n}\sum_{i=1}^n \int \X_i dF_i(\X_i|\Delta_i \O_i, \kb{\bmu}_{r},\Sigma_{r})
	\label{eqn:update:mean}
\end{align}
and
\begin{align}
	\Sigma_{r+1}= \frac{1}{n}\sum_{i=1}^n \int \X_i^\T \X_i
	dF_i(\X_i|\Delta_i \O_i,
	\kb{\bmu}_{r},\Sigma_{r})-\kb{\bmu}_{r+1}^\T\kb{\bmu}_{r+1}.
	\label{eqn:update:var}
\end{align}
where $F_i(\X_i|\Delta_i,\O_i,\kb{\bmu}_{r},\Sigma_{r})$ is the conditional
distribution of $\kb{X}_i$ given its shape $\Delta_i \O_i$. 

Note that expectations in \eqref{eqn:update:mean} and \eqref{eqn:update:var} can be evaluated using the results of Theorem~\ref{theo:cond:exp} and for the simplest case where
$\bSigma=\sigma^2  \I_{mk}$ the update step for the mean is as the first equation of Theorem~\ref{theo:cond:exp} and the corresponding update step for variance would be just a simple scalar calculation as
\begin{align}
	mk\sigma_{r+1}^2= \frac{1}{n}\sum_{i=1}^n \int tr(\X_i^\top \X_i)
	dF_i(\X_i|\Delta_i \O_i,
	\kb{\bmu}_{r},\sigma^2_{r} \I_{mk})-tr(\kb{\bmu}_{r+1}\kb{\bmu}_{r+1}^\T).
\end{align}

\subsection{Extension to linear regression model with shape response and general covariates}

Assume that the data-generating process is such that the $\X_i(t)$ are generated according to a regression model with shape response and shape covariates as follows
\begin{equation}
\X=\beta_0+\sum_{j=1}^p \beta_j z_{ij} + \epsilon_i
\end{equation}
where $\beta_j$ are the regression coefficient functions, $z_{ij}$ are the covariates and $\epsilon_i$ are the error terms. Assume that the error terms are independent and identically distributed as $N(0,  \I_{m}\otimes \bSigma)$. Then the EM algorithm can be adapted to this regression setting by treating the shape variables as the missing data. The update steps for the regression coefficients $\beta_j(t)$ and the variance $\sigma^2$ can be derived similarly to the previous section, with the expectations being taken with respect to the conditional distribution of the shape variables given the observed data and the current estimates of the parameters. The key difference in the regression setting is that the mean structure of the model is now a function of the covariates, which will require additional calculations in the E-step of the EM algorithm to account for the regression structure. Assume that time $t$ is discretised into $n$ time points, and a polynomial regression on the landmark space: $\beta_j =\A_j $ $ z_{ij}=t_i^j$ hence the regression coefficients are the matrices $\A_j$ for $j=0,1,...,p$ and the regression model can be expressed as
\begin{equation}
\X_{i}=\sum_{j=0}^p \A_j t_i^j + \epsilon(t_i)=
\mathcal{A} \mathcal{B}_p(t_i) + \epsilon(t_i)	
\end{equation}
where $\mathcal{A}=[\A_0, \A_1, ..., \A_p]$ a $m \times (p+1)k$ matrix of regression coefficients and $\mathcal{B}_p(t)= \begin{bmatrix}
1, t, ..., t^p	
\end{bmatrix}^\T \otimes \I_k$ is the design matrix depending on time $t$ and $\epsilon(t_i) \sim N(\I_k \times \bSigma)$.

While a more general regression model can be developed as in the context of size-and-shape spaces(see \cite{Drydenb}), the same approach can be adapted to the shape space by considering the appropriate decomposition of the data and the corresponding likelihood function. The key idea is to express the likelihood function in terms of the regression coefficients and the variance, and then derive the update steps for these parameters using the EM algorithm. We illustrate the method for this curve regression model. 
For example, given $l$ curve observations at $n$ time points: $(\Delta_{i,j} \O_{i,j}):i=1,2, ...,n; j=1,2, ...,l$ then we can impute the full data $\X_{i,j}$ for each time $t_i$ and curve $j$ using the conditional distribution of $\X_i(t)$ given the observed shape variables $\Delta_{i,j} \O_{i,j}$ 
\[
\X^F_{i,j}(t)=\int \X_{i,j}(t) dF_i(\X_{i,j}(t)|\Delta_{i,j} \O_{i,j}, \mathcal{A}^{(r)} \mathcal{B}_p(t_i), \I_{k}\otimes \bSigma^{(r)})
\]
and the standard least squares arguments implemented in the $Q$ function imply that the update steps for the regression coefficients and variance are the terms minimizing the least squares 
\[ 
\sum_{i=1}^{n}\sum_{j=1}^l \|\X^F_{i,j}(t)-\mathcal{A} \mathcal{B}_p(t_i)\|^2_{\bSigma^{-1}}
\]
which can be expressed in terms of the imputed full data as
\[\mathcal{A}^{(r+1)}=\frac{1}{ l}\sum_{i=1}^n \sum_{j=1}^l \X^F_{i	,j} \mathcal{B}_p(t_i)^\T \left( \sum_{i=1}^n \mathcal{B}_p(t_i) \mathcal{B}_p(t_i)^\T \right)^{-1}\]
and the covariance update minimises the resulting residuals:
\[\bSigma^{(r+1)}=\frac{1}{ l} \sum_{i=1}^n \sum_{j=1}^l (\X^F_{i,j}-\mathcal{A}^{(r+1)} \mathcal{B}_p(t_i))^\T (\X^F_{i,j}-\mathcal{A}^{(r+1)} \mathcal{B}_p(t_i))\]
After a careful parametrisation of $A_i$'s one can ensure the identifiability of the regression coefficients and therefore the update steps result in the increasing sequence until convergence.

\section{General idea of the HG algorithm and its version for $\mathcal{C}^\alpha$}
Assume that a numerical value of some vector function $\mathcal{K}(\btheta^{(0)})$ at some point $\btheta^{(0)} \in \Theta$ is given. The holonomic gradient (HG) algorithm evaluates $\mathcal{K}(\btheta^{(1)})$ at any other point $\btheta^{(1)}$. Here, the term \emph{gradient} refers to the gradient vector function itself $\mathcal{K}(\btheta)$, which has the property such that the higher order partial derivatives can be expressed as a linear function of first order ones. 
In particular, there exist $d$ matrices $\Pf^i(\btheta)$ such that
\begin{equation}
\frac{\partial \mathcal{K}(\btheta)}{\partial \theta_i} = 
\Pf^i(\btheta)
\mathcal{K}(\btheta)\quad i=1,2,...,d.	
\label{eqn:Pfaff}
\end{equation}

The algorithm is based on the following lemma.

\begin{lemma}
Let $\bar{\btheta}(\tau)$, $\tau \in [0,1]$, be a smooth curve in $\Theta$ such that $\bar{\btheta}(0) = \btheta^{(0)}$ and $\bar{\btheta}(1) = \btheta^{(1)}$. Put $\bar{\mathcal{K}}(\tau) = \mathcal{K}(\bar{\btheta}(\tau))$. Then $\bar{\mathcal{K}}(\tau)$ is the solution of the ordinary differential equation (ODE)
\[
\frac{d \bar{\mathcal{K}}(\tau)}{d\tau} = \sum_{i=1}^{d} \frac{d \bar{\btheta}_i(\tau)}{d\tau} \Pf^i(\bar{\btheta}(\tau)) \bar{\mathcal{K}}(\tau),
\]
with the initial condition $\bar{\mathcal{K}}(0) = \mathcal{K}(\btheta^{(0)})$. In particular, $\bar{\mathcal{K}}(1) = \mathcal{K}(\btheta^{(1)})$.
\end{lemma}

\begin{proof}

By differentiation of composite functions, we have
\[
\frac{d \mathcal{K}(\bar{\btheta}(\tau))}{d\tau} = \sum_{i=1}^{d} \frac{d \bar{\btheta}_i(\tau)}{d\tau} \frac{\partial \mathcal{K}(\bar{\btheta}(\tau))}{\partial \bar{\btheta}_i} = \sum_{i=1}^{d} \frac{d \bar{\btheta}_i(\tau)}{d\tau} \Pf^i(\bar{\btheta}(\tau)) \mathcal{K}(\bar{\btheta}(\tau)),
\]
where the last equality uses the Pfaffian definition \eqref{eqn:Pfaff}. This proves the ODE. The initial condition is obvious.

One can use the `deSolve` package in R to numerically solve the ODE described above. The ODE is of the form

\[
\frac{d \bar{\mathcal{K}}(\tau)}{d\tau} = \sum_{i=1}^{d} \frac{d \bar{\btheta}_i(\tau)}{d\tau} \Pf_i(\bar{\btheta}(\tau)) \bar{\mathcal{K}}(\tau)
\]
\end{proof}

\paragraph{The HG Algorithm.}
A natural choice of $\bar{\btheta}(\tau)$ is the segment
\[
\bar{\btheta}(\tau) = (1 - \tau)\btheta^{(0)} + \tau \btheta^{(1)},
\]
connecting $\btheta^{(0)}$ and $\btheta^{(1)}$.

Key ingredients for implementation are:

\begin{center}
	\begin{tabular}{|p{0.35\textwidth}|p{0.35\textwidth}|p{0.20\textwidth}|}
\hline
\textbf{Input} & \textbf{Algorithm} & \textbf{Output} \\
\hline
\begin{minipage}[t]{0.30\textwidth}\vspace{2pt}
\begin{itemize}
	\item Linear curve in $\tau \in [0,1)$: $$\bar{\btheta}(\tau) = (1 - \tau)\btheta^{(0)} + \tau \btheta^{(1)}$$ 
	\item $\mathcal{K}(\btheta^{(0)})=\bar{\mathcal{K}}(0)$ (initial value computation see Section \ref{subsection:start:point})
\end{itemize}
\end{minipage}
&
\begin{minipage}[t]{0.30\textwidth}\vspace{2pt}
\begin{itemize}
	\item Solve the ODE for $$\bar{\mathcal{K}}(\tau)=\mathcal{K}(\bar{\btheta}(\tau))
	$$ by a Runge-Kutta method with the required tolerance $\delta$.
\end{itemize}
\end{minipage}
&
\begin{minipage}[t]{0.25\textwidth}\vspace{2pt}
\begin{itemize}
	\item $\bar{\mathcal{K}}(1)=\mathcal{K}(\btheta^{(1)})$
\end{itemize}
\end{minipage}
\\
\hline
\end{tabular}

\end{center}

Here, the tolerance $\delta$ refers to the input to the Runge-Kutta solver. More specifically, for the \texttt{rk} function in the \texttt{deSolve} package in R, the tolerance $\delta$ refers to both the \texttt{rtol} and \texttt{atol} arguments.

\subsection{Pfaffian matrices of $\mathcal{C}^\alpha(\btheta)$}
 In this section we will derive the Pfaffian matrices that are needed for the evaluation of \eqref{Key:eqn} in shape spaces which in notation above correspond to $m=3$ case. The key idea is to evaluate the gradient of the term related to integration with both uniform measure in $\SO(3)$ and size $s$. Namely, we will evaluate the gradient of the term $\mathcal{C}^\alpha (\btheta)$ in \eqref{Key:eqn}.	
 The key equations that we will use in the ODE below are the following results for the partial derivatives relations of $\mathcal{C}^\alpha(\btheta)$ which are derived in the next two lemmas:
 \begin{lemma}
Let $\mathcal{C}^\alpha(\btheta)=\int_{R^+} s^\alpha e^{-\frac{s^2}{2}} c(s \btheta)ds$ and $\mathcal{G}_i^\alpha = \frac{\partial \mathcal{C}^\alpha(\btheta)}{\partial \theta_i}$ for $i=1,\ldots,p$. Then
\begin{align}
\sum_{i=1}^p \mathcal{G}_i^\alpha &= \mathcal{C}^{\alpha+1}(\btheta) \label{eqn:sum:partial} \\
(\alpha+1)\mathcal{C}^\alpha(\btheta) &= \mathcal{C}^{\alpha+2}(\btheta) - \sum_{i=1}^p \theta_i \mathcal{G}_i^\alpha=\sum_{i=j} \partial_i\mathcal{G}_i+\sum_{i=1}\sum_{i\ne k}\frac{\mathcal{G}_i-\mathcal{G}_k}{2(\theta_i-\theta_k)} -\sum_{i=1}^p\theta_i \mathcal{G}_i 
\label{eqn:sum:partial:1}\\
&=\sum_{i=j} \partial_i\mathcal{G}_i +\sum_{i=1}^p\beta_i \mathcal{G}_i
\label{eqn:sum:partial:2}
\end{align}
where
\[
\beta_i=-\theta_i+\sum_{k=1}^{p}\frac{1}{(\theta_i-\theta_k)} 
\]
\label{lemma:sum:partial}
\end{lemma}

\begin{lemma}
Based on equations \eqref{eqn:sum:partial},\eqref{eqn:sum:partial:1} and \eqref{eqn:sum:partial:2} we can derive the following expressions for the second and third order partial derivatives of $\mathcal{C}^\alpha(\btheta)$:
$$
\mathcal{G}_{i j k}=\frac{\partial^3\mathcal{G}}{\partial\theta_i \partial\theta_j \partial\theta_k}=\left \{ \begin{matrix}
\frac{\mathcal{G}_i}{4(\theta_i-\theta_j)(\theta_i-\theta_k)}+\frac{\mathcal{G}_j}{4(\theta_j-\theta_i)(\theta_j-\theta_k)}+\frac{\mathcal{G}_k}{4(\theta_k-\theta_i)(\theta_k-\theta_j}&i\ne j \ne k \ne i \\
\frac{3}{4}\frac{\mathcal{G}_i-\mathcal{G}_j}{(\theta_i-\theta_j)^2}
-\frac{\mathcal{G}_{jj}}{2(\theta_i-\theta_j)}& i\ne j=k\ne i\\
({\alpha+1})\mathcal{G}_{i}-\sum_{r\ne i} \mathcal{G}_{irr}-\sum_{r=1}^p\sum^p_{r\ne m=1}\mathcal{G}_{irm} +\sum_{m=1}^p\theta_m \mathcal{G}_{im}+\mathcal{G}_{i}& i=j=k
\end{matrix}
\right . 
$$
\label{lemma:partial:derivatives}
\end{lemma}

Note that the more demanding term $\mathcal{G}_{i j k}$ for $i=j=k$ case are computed based on the previous two cases, explicitly that can be written as(see proof of the lemma): 
\begin{eqnarray*}
\mathcal{G}_{iii} &=& \left(\alpha+1 - \sum_{j \ne i}^p \left( \frac{\beta_j}{2(\theta_i - \theta_j)} + \frac{3}{4(\theta_i - \theta_j)^2} \right) - \frac{\partial \beta_i}{\partial \theta_i} \right) \mathcal{G}_i  - \beta_i \mathcal{G}_{ii}\\
&+&  \sum_{j \ne i}^p \left( \frac{3}{4(\theta_j - \theta_i)^2} - \frac{\partial \beta_j}{\partial \theta_i} - \frac{\beta_j}{2(\theta_j - \theta_i)} \right) \mathcal{G}_j - \sum_{j \ne i}^p \frac{1}{2(\theta_j - \theta_i)} \mathcal{G}_{jj}
\end{eqnarray*}

We can now define the Pfaffian matrices that will be used in the holonomic gradient method.
Let $$\mathcal{K^\alpha}= (\mathcal{G}^\alpha_1, \ldots, \mathcal{G}^\alpha_p, \mathcal{G}^\alpha_{11}, \ldots, \mathcal{G}^\alpha_{pp})^\T$$ and define the Pfaffian matrices $\Pf^k(\alpha)$ ($k=1,\ldots,p$) by
\[
\frac{\partial \mathcal{K^\alpha}}{\partial \theta_k} = \Pf^k(\alpha) \mathcal{K^\alpha}
\]
where $\Pf^k(\alpha)$ is a $2p \times 2p$ matrix whose entries are determined as follows:

\begin{itemize}
	\item For $1 \leq j \leq p$ (first $p$ rows):
	\[
	\Pf^k_{j,\ell} =
	\begin{cases}
		\dfrac{1}{2(\theta_j - \theta_k)}, & \ell = j,\, j \neq k \\
		\dfrac{1}{2(\theta_k - \theta_j)}, & \ell = k,\, j \neq k \\
		1, & \ell = j+p,\, j = k \\
		0, & \text{otherwise}
	\end{cases}
	\]
	\item For $p+1 \leq j \leq 2p$ (last $p$ rows), let $i = j - p$:
	\begin{itemize}
		\item If $i \neq k$:
		\[
		\Pf^k_{j,\ell} =
		\begin{cases}
			-\dfrac{3}{4(\theta_i - \theta_k)^2}, & \ell = i \\
			\dfrac{3}{4(\theta_i - \theta_k)^2}, & \ell = k \\
			\dfrac{1}{2(\theta_i - \theta_k)}, & \ell = i+p \\
			0, & \text{otherwise}
		\end{cases}
		\]
		\item If $i = k$:
		\[
		\Pf^k_{j,\cdot} = \kb{Q}_k - \sum_{r \neq k} \Pf_{krr} - \sum_{r=1}^p \sum_{\substack{m=1 \\ m \neq r}}^p \Pf_{krm}
		\]
		where $\kb{Q}_k$ is a $2p$-vector with
		\[
		\kb{Q}_k(\ell) =
		\begin{cases}
			\alpha + 2 + \sum_{m \neq k} \dfrac{\theta_m}{2(\theta_k - \theta_m)}, & \ell = k \\
			-\dfrac{\theta_m}{2(\theta_k - \theta_m)}, & \ell = m \neq k \\
			\theta_k, & \ell = k+p \\
			0, & \text{otherwise}
		\end{cases}
		\]
		and $\Pf_{krr}$, $\Pf_{krm}$ are the $2p$-vectors corresponding to the third derivatives as in Lemma~\ref{lemma:partial:derivatives} generating $\mathcal{G}_{irr}$ and $\mathcal{G}_{irm}$.
	\end{itemize} 
\end{itemize}

The Pfaffian system defines an ideal in the ring of differential operators, for which the holonomic rank is defined; see the appendix of \cite{hgd} for details. It is known that the holonomic rank is equal to the number of rows (and columns) in the Pfaffian matrices if the integrability condition
\[
    \frac{\partial}{\partial\theta_i}\Pf^j + \Pf^j\Pf^i = \frac{\partial}{\partial\theta_j}\Pf^i + \Pf^i\Pf^j
\]
is satisfied for any $i$ and $j$. Since our Pfaffian matrix has the size $2p\times 2p$, we expect the holonomic rank to be $2p$. In fact, the following lemma holds.

\begin{lemma}
    The holonomic rank of the Pfaffian system is 8 when $p=4$.
\end{lemma} 
\begin{proof}
    It is sufficient to prove that the Pfaffian matrices satisfy the integrability condition.
    The proof for $p=4$ is done with the help of a symbolic computation on Macaulay2. See \verb+check_dim4.m2+.
\end{proof}

\textbf{Remarks on the Pfaffian matrices}:

\begin{itemize}
\item 
Note that in the construction of Pfaffians the parameter $\alpha$ appears only in the definition related to the $k+p$ row of $\Pf^k(\alpha)$ via  entries of $\kb{Q}_k$ as above namely,
\begin{equation}
	\Pf^k(\alpha) = \Pf^k(0) + \alpha \kbm{E}_{k+p,k} 
	\label{eq:pfaffian_alpha}
\end{equation}
where $\kbm{E}_{k+p,k}$ is the matrix with all zeros except for the $(k+p,k)$ entry which is 1.

\item 
For a particular choice of $\alpha$ and $\btheta$ and the corresponding Pfaffian matrices $\Pf^k(\alpha)$  identity \eqref{eqn:sum:partial} implies that
\[
 \mathcal{C}^{\alpha+1}(\btheta)=\int_{R^+} s^{\alpha+1} e^{-\frac{s^2}{2}} c(s \btheta) ds=\mathcal{C}^{\alpha+1}(\btheta)=\sum_{i=1}^p \mathcal{G}_i^{\alpha}= (\kbm{1},\kbm{0})^\T \mathcal{K}^{\alpha}
\]
where $\bf{1}$ and $\bf{0}$ are the vectors of ones and zeros of length $p$.
 Applying partial derivatives with respect to all $\theta_k$ we obtain the corresponding $\mathcal{K}^{\alpha+1}$ as
\[
\mathcal{K}^{\alpha+1}=
\cR(\alpha) \mathcal{K}^{\alpha}\quad \text{where} \quad \cR(\alpha)=
\sum_{k=1}^{p} \Pf^k(\alpha)
\]
establishing therefore this recurence:
\[
K^{\alpha} = \cR(\alpha-1) \cR(\alpha-2) \cdots \cR(1) \mathcal{K}^{0}.
\]
This  can be particularly useful for the case when $\alpha$ is large as one can evaluate numerically the terms only for the low initial value $\alpha=0$ leading therefore to highly accurate evaluations.  
\item 
Using the fact that 
\[
\mathcal{C}^{\alpha+2}(\btheta)=(\kbm{1},\kbm{0})^\T \mathcal{K}^{\alpha+1}=(\kbm{1},\kbm{0})^\T \cR(\alpha+1) \mathcal{K}^{\alpha} 
\]
and \eqref{eqn:sum:partial:1} we can rewrite the expression for $\mathcal{C}^{\alpha}(\btheta)$ as follows
\begin{equation*}
\mathcal{C}^{\alpha}(\btheta)=\frac{1}{\alpha+1}\left( (\kbm{1},\kbm{0})^\T \cR(\alpha+1) K^{\alpha}-\sum_{k=1}^{p} \theta_k \mathcal{G}_k^{\alpha}\right)=\frac{1}{\alpha+1} \left( (\kbm{1},\kbm{0})^\T \cR(\alpha+1) -(\btheta,\kbm{0})^\T \right) \mathcal{K}^{\alpha}
\end{equation*}

\end{itemize}

Therefore that we can evaluate $\mathcal{C}^{\alpha}(\btheta)$ and $\mathcal{K}^{\alpha}$ directly from  $\mathcal{C}^{0}(\btheta)$  and $\mathcal{K}^{0}$ as follows:
\begin{theorem}
For any positive integer $\alpha$ 
the following iterative relationships hold:
\[
\mathcal{C}^{\alpha}(\btheta)=\frac{1}{\alpha+1} \left( (\kbm{1},\kbm{0})^\T \cR(\alpha+1) -(\btheta,\kbm{0})^\T \right)\cR(\alpha-1) \cR(\alpha-2) \cdots \cR(1) \mathcal{K}^{0} 
\]
\[
K^{\alpha} = \cR(\alpha-1) \cR(\alpha-2) \cdots \cR(1) \mathcal{K}^{0}.
\]
where $\cR(\alpha)=\sum_{k=1}^{p} \Pf^k(\alpha)= p \Pf^k(0) + \alpha \sum_{k=1}^{p} \kbm{E}_{k+p,k}$ and $\mathcal{K}^0$ is the corresponding vector of the first and second order derivatives of:
\[
\mathcal{C}^{0}(\btheta)=\int_{R^+} e^{-\frac{s^2}{2}} c(s \btheta) ds
\]
\label{Theo:iterative}
\end{theorem}

\subsection{Working the log transformed version: $\nabla \log \mathcal{C}^\alpha$}
For more numerical stability we use the transformed version of 
$
\mathcal{K}(\btheta)$, which is defined as
\[
\mathcal{M}
 =\begin{pmatrix}\log(\mathcal{C}^{\alpha}) \\ \frac{\mathcal{K^{\alpha}}(\btheta)}{\mathcal{C}^{\alpha}}\end{pmatrix}
=
\left( \log(\mathcal{C}^{\alpha}),\frac{\mathcal{G}^\alpha_1}{\mathcal{C}^{\alpha}}, \cdots , \frac{\mathcal{G}^\alpha_p}{\mathcal{C}^{\alpha}}\\,\frac{\mathcal{G}^\alpha_{11}}{\mathcal{C}^{\alpha}},\cdots , \frac{\mathcal{G}^\alpha_{pp}}{\mathcal{C}^{\alpha}}\right)^\T
\] 
Let the $\bar{\btheta}(\tau)$ denote the curve in the parameter space.
\begin{lemma}
The vector $\mathcal{M}(\bar{\btheta}(\tau))$ satisfies the following ODE:
\begin{align*}
&\frac{d \mathcal{M}(\bar{\btheta}(\tau))}{d\tau}\\ 
&= \left( \sum_{i=1}^{p} \frac{d \bar{\btheta}_i(\tau)}{d\tau} \mathcal{M}_{1+i}^{\alpha}(\bar{\btheta}(\tau)), \overbrace{\sum_{i=1}^{p} \frac{d \bar{\btheta}_i(\tau)}{d\tau} \Pf_i(\bar{\btheta}(\tau)) \mathcal{M}_{-1}^{\alpha}(\bar{\btheta}(\tau)) -  \left( \sum_{i=1}^{p} \frac{d \bar{\btheta}_i(\tau)}{d\tau} \mathcal{M}_{1+i}^{\alpha}(\bar{\btheta}(\tau)) \right) \circ \mathcal{M}_{-1}^{\alpha}(\bar{\btheta}(\tau))}^{\text{vector of length $2p$}} 
\right)^\T
\end{align*}
where $\circ$ denotes the Hadamard (elementwise) product of vectors.
\label{lemma:log:transformed}
\end{lemma}


Using the recursive relations form Theorem~\ref{Theo:iterative} we can  generate the vector $\mathcal{M}^{\alpha}_{-1} \in \mathbb{R}^{2p}$ (the last $2p$ components of $\mathcal{M}^{\alpha}$) as
\begin{equation}
	\mathcal{M}^{\alpha}_{-1} = \frac{\cR(\alpha-1) \cdots \cR(1) \mathcal{K}^{0}}{\frac{1}{\alpha+1} \left( (\mathbf{1},\mathbf{0})^\T \cR(\alpha+1) -(\btheta,\mathbf{0})^\T \right)\cR(\alpha-1) \cdots \cR(1) \mathcal{K}^{0}}
	\label{eqn:M-1}
\end{equation} 
while $\nabla_{\bPhi}(\log \mathcal{C}^\alpha(\btheta))=\kb{T}
\nabla_{\btheta}(\log \mathcal{C}^\alpha(\btheta))= \kb{T} \mathcal{M}^\alpha_{-1}(\btheta)
$,
where $\mathcal{M}^\alpha_{-1}(\btheta)$ is constructed as in \eqref{eqn:M-1} and $\kb{T}$ as in \eqref{Tmatrix}. 
Note that the ratios ${M}^\alpha_{-1}(\btheta)$ lead to numerical stability even for large number of $\alpha$ as a rescaling  like $\frac{\mathcal{R}(\alpha-i)}{\vnorm{\mathcal{R}(\alpha-i)}}$ can be applied to ensure that.

\subsection{Generating a good starting point for the $\mathcal{K}$ vector}
\label{subsection:start:point}
The algorithm above requires a starting point $\mathcal{K}(\btheta^{(0)})$ for the vector $\mathcal{K}$. 
In fact we need to implement this only for $\alpha=0$ as the rest of the values can be generated iteratively as in Theorem~\ref{Theo:iterative}. 

\begin{lemma} 
Taylor expansions calculations to 
\[
\mathcal{C}^\alpha(\btheta)= \int_0^\infty e^{-s^2/2} s^\alpha c(s \btheta)\, ds
\]
where \( c(s \btheta) \) is the normalizing constant of the Bingham distribution on the sphere, and \( \btheta \in \mathbb{R}^4 \) are
\begin{align*}
\mathcal{C}^\alpha(\btheta)&= \sum_{k=0}^{\infty} \frac{2^{\alpha/2 + k/2}}{k!} \Gamma\left( \frac{\alpha + k + 1}{2} \right)
\sum_{r_1 + \dots + r_4 = k} \binom{k}{r_1, \dots, r_4} \theta_1^{r_1} \cdots \theta_4^{r_4}
\frac{\Gamma(2)}{\Gamma(2 + k)} \prod_{i=1}^4 \frac{\Gamma(\tfrac{1}{2} + r_i)}{\Gamma(\tfrac{1}{2})}
\end{align*}
The first and second derivatives with respect to \( \theta_j \) are:
\begin{align*}
\frac{\partial \mathcal{C}^\alpha(\btheta)}{\partial \theta_j} &= \sum_{k=0}^{\infty} \frac{2^{\alpha/2 + k/2}}{k!} \Gamma\left( \frac{\alpha + k + 1}{2} \right)
\sum_{r_1 + \dots + r_4 = k} \binom{k}{r_1, \dots, r_4} \theta_1^{r_1} \cdots \theta_4^{r_4}
\frac{\Gamma(2)}{\Gamma(2 + k)} \prod_{i=1}^4 \frac{\Gamma(\tfrac{1}{2} + r_i)}{\Gamma(\tfrac{1}{2})}
\cdot \frac{r_j}{\theta_j}
\\
\frac{\partial^2 \mathcal{C}(\alpha, \btheta)}{\partial \theta_j^2} &= \sum_{k=0}^{\infty} \frac{2^{\alpha/2 + k/2}}{k!} \Gamma\left( \frac{\alpha + k + 1}{2} \right)
\sum_{r_1 + \dots + r_4 = k} \binom{k}{r_1, \dots, r_4} \theta_1^{r_1} \cdots \theta_4^{r_4}
\frac{\Gamma(2)}{\Gamma(2 + k)} \prod_{i=1}^4 \frac{\Gamma(\tfrac{1}{2} + r_i)}{\Gamma(\tfrac{1}{2})}
\cdot \frac{r_j(r_j-1)}{\theta_j^2}
\end{align*}
\label{lemma:3}
\end{lemma} 

\section{Numerical evidence and applications to 3-D shape inference}


\subsection{Simulation study}

We perform first a simulation study where we compare the procrustes mean estimator with the maximum likelihood estimator obtained using the HG algorithm for the induced shape distribution from $N(\bmu, \sigma^2 I_3\otimes I_k )$. 
Let $Y_1, \ldots, Y_N$ be independent samples from the matrix normal distribution $N(\bmu, \sigma^2 I_3\otimes I_k )$, where $\bmu$ is a $3 \times k$ matrix representing the mean shape, and $\sigma^2$ is the variance parameter. For a particular
\[
\bmu\propto diag(1,2,3) \quad \text{such that}\quad \vnorm{\bmu}=1
\]
and sigma=0.1, we generate $N=1000$ samples and compute the Procrustes mean estimator and the maximum likelihood estimator (MLE) using the HG algorithm. We repeat this process for 100 Monte Carlo simulations and report the average estimation errors for both methods.



\begin{table}[h!]
\centering
\begin{tabular}{l c c}
\hline
Statistic & N=1000 & N=300 \\
\hline
$\rho(\mu_{MLE}, \bmu)$ & 0.006686488 & 0.01909041 \\
$\rho(\mu_{proc}, \bmu)$ & 0.008347089 & 0.01973919 \\
relative\_improvement & 19\% & 2.928159 \% \\
$\frac{\sigma_{mle}}{\sigma_{true}}$ & 1.078630888 & 1.10165839 \\
$\frac{\sigma_{proc}}{\sigma_{true}}$ & 0.766706178 & 0.76557284 \\
\hline
\end{tabular}
\caption{Summary of computed statistics}
\end{table}
Another set of simulation examples is shown in the Figures 1 and 2, where the riemannian distance and estimation of sigma are shown for the two methods. Clearly the MLE obtained using the HG algorithm outperforms the Procrustes mean estimator in terms of estimation accuracy. Unlike the Procrustes estimators, which have a clear bias, the MLE accuracy is improved as the number of samples increases, as expected.
\begin{figure}[ht]
\centering
\includegraphics[width=0.6\textwidth]{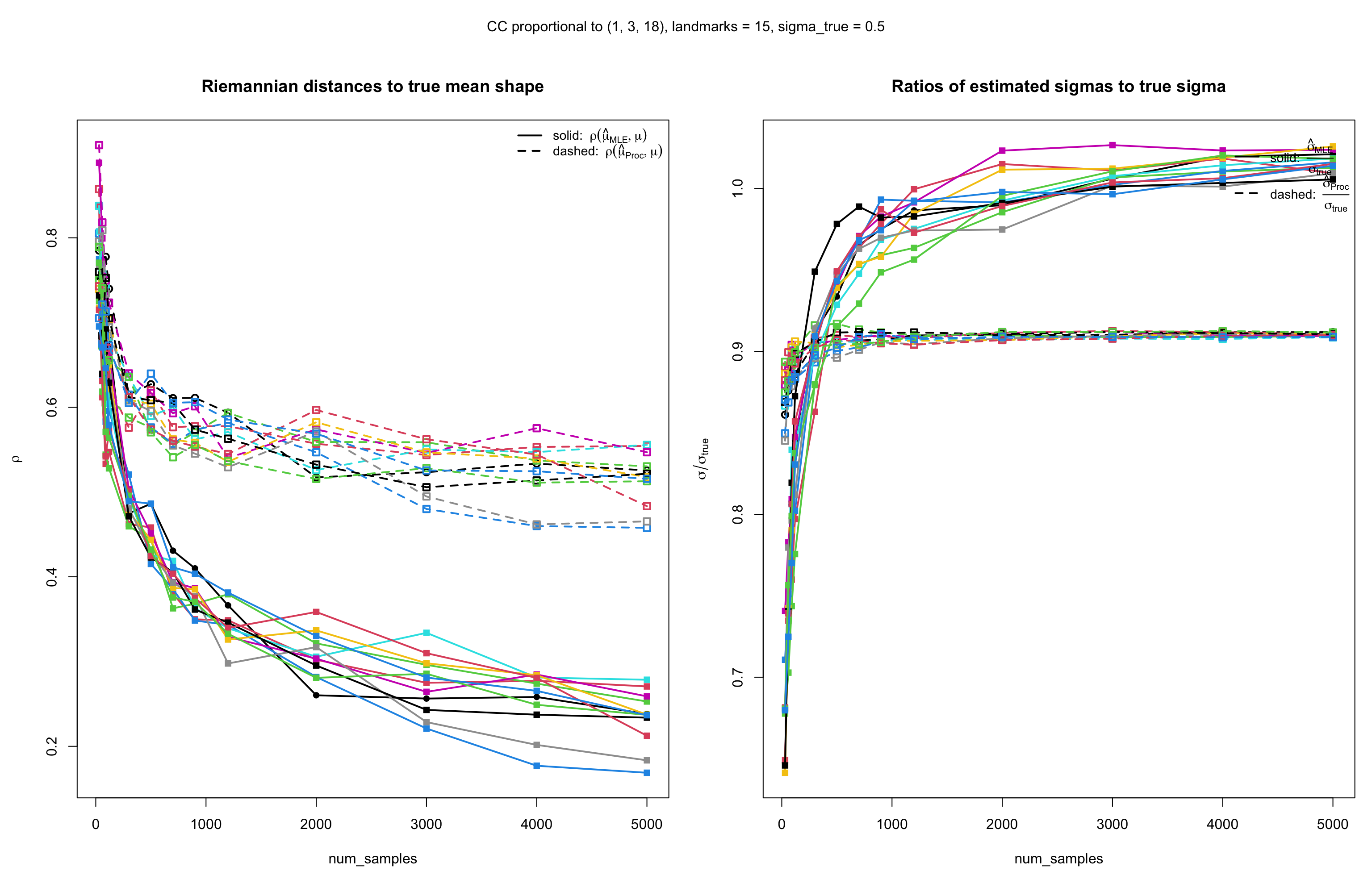}
\caption{Simulation study results comparing MLE (via HGM) and Procrustes estimators for a set of sample sizes up to 3000 for 15 landmarks. }
\label{fig:sim_results}
\end{figure}

\begin{figure}[ht]
\centering
\includegraphics[width=0.6\textwidth]{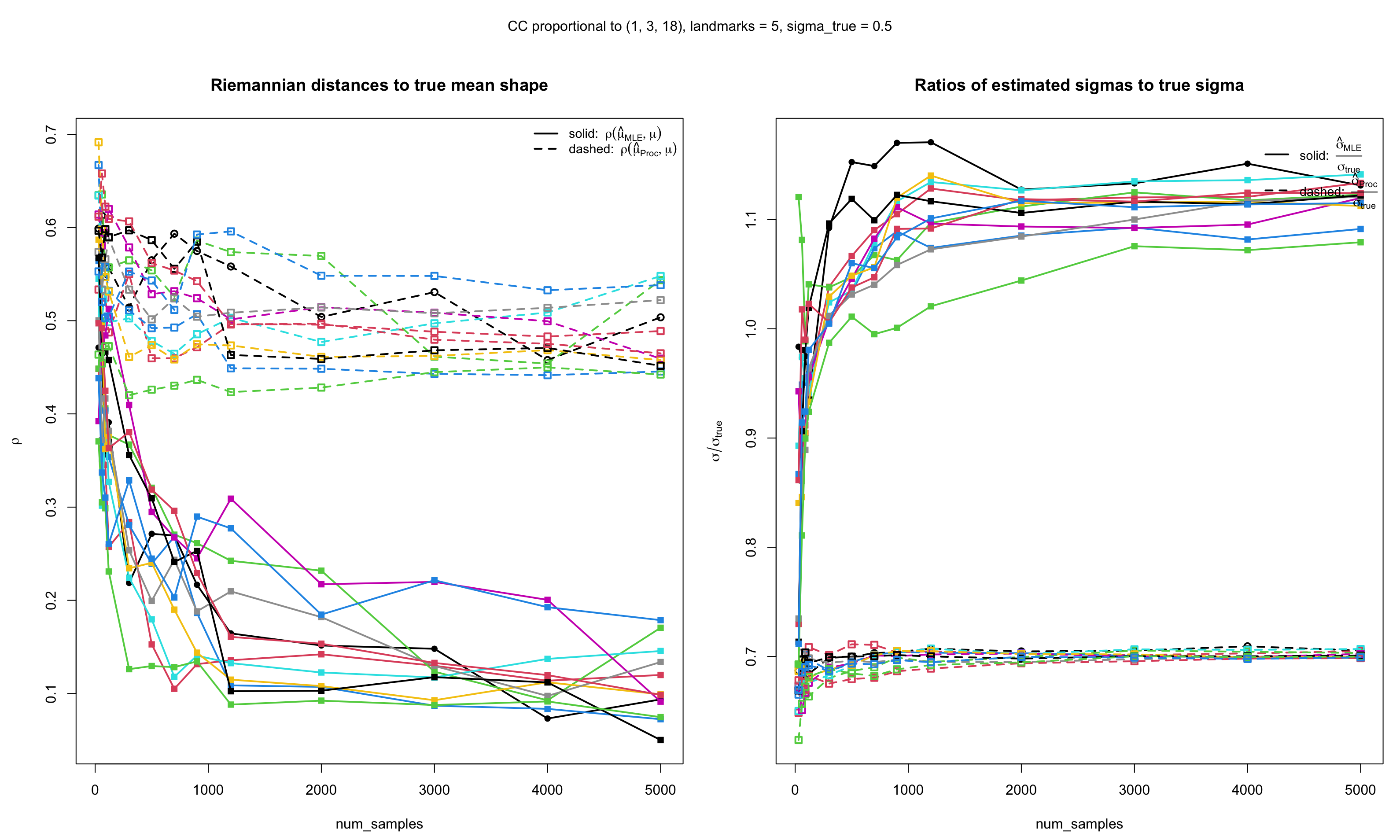}
\caption{Simulation study results comparing MLE (via HGM) and Procrustes estimators for a set of sample sizes up to 3000 for 15 landmarks. }
\label{fig:sim_results2}
\end{figure}

From the results, we observe the same features observed in the size-and-shape case reported in \cite{Drydenb}. In particular
\begin{itemize}
	\item The MLE obtained using the HG algorithm outperforms the Procrustes mean estimator in terms of estimation accuracy at some $19\%$ improvement.

	\item The ratio of the estimated variance to the true variance for both methods shows that the MLE is closer to the true variance, while the procrustes variance estimator underestimates the original variability.	
\end{itemize}

\subsection{Two-sample test for shape or size-and-shape differences}\label{sec:two-sample-test}
Given two independent samples of shapes (or size-and-shape configurations), $\{X_1, \ldots, X_{n_1}\}$ and $\{Y_1, \ldots, Y_{n_2}\}$, we wish to test whether they come from the same distribution. The null hypothesis is $H_0: P_X = P_Y$ against the alternative $H_1: P_X \neq P_Y$, where $P_X$ and $P_Y$ are the distributions of the two samples in shape space.

We use the maximum likelihood estimates (MLEs) of the model parameters for each group, denoted $\hat{\theta}_X$ and $\hat{\theta}_Y$, and compute the log-likelihoods $\ell_X$ and $\ell_Y$ for each sample under their respective MLEs. We also compute the log-likelihood $\ell_{XY}$ for the pooled sample under the MLE $\hat{\theta}_{XY}$.
 
\begin{figure}[ht]
\centering
\begin{minipage}[t]{0.49\textwidth}
\centering
\includegraphics[width=\textwidth]{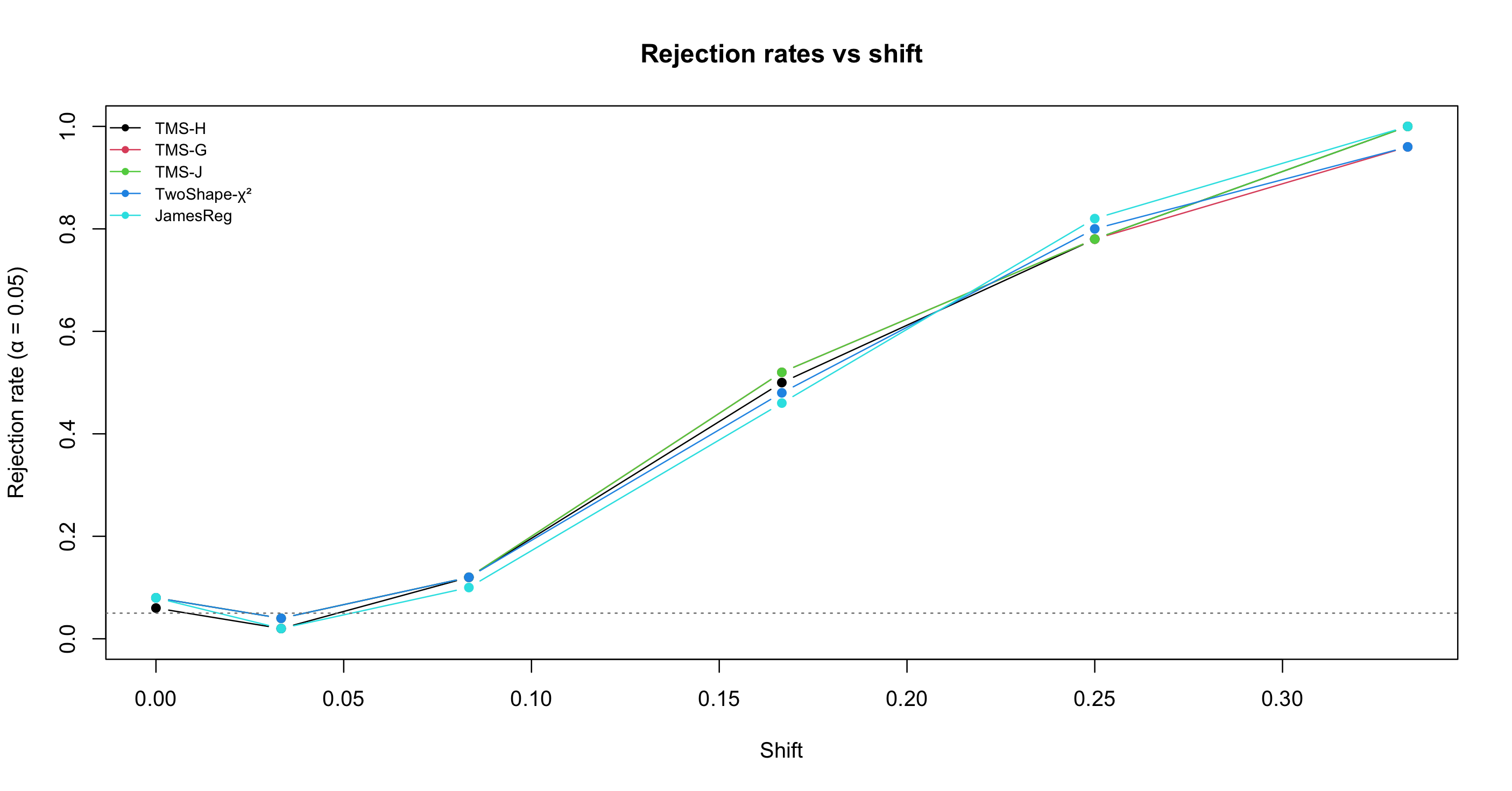}
\\[-0.2em]
\end{minipage}\hfill
\begin{minipage}[t]{0.49\textwidth}
\centering
\includegraphics[width=\textwidth]{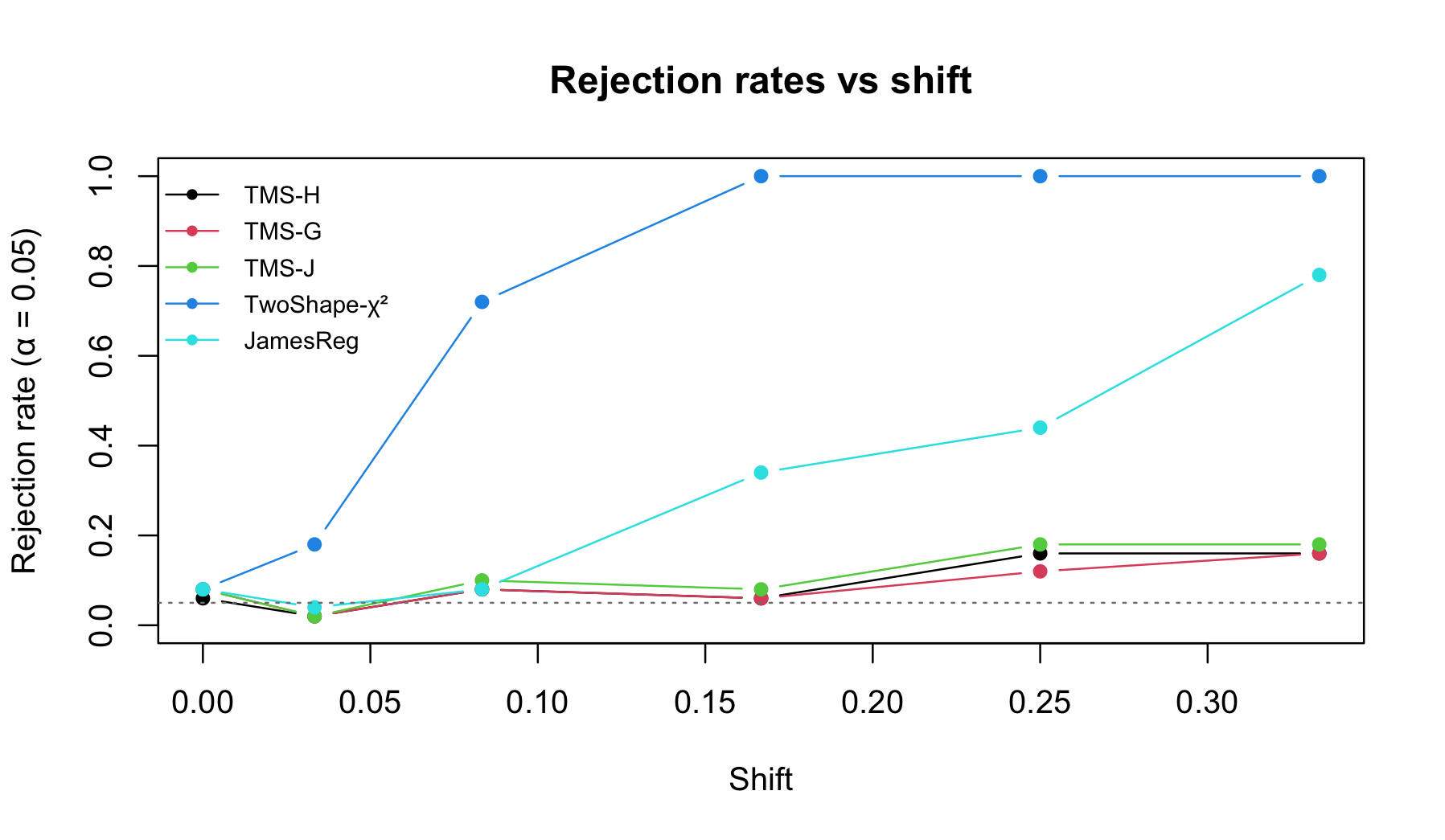}
\\[-0.2em]
\end{minipage}
\caption{Comparison of rejection rates for our likelihood-ratio test and Procrustes-based tests: (left) mean shift scenario (right) equal mean but variance shift scenario (our test in blue, \cite{PrestonWood2010} bootstrap  in light blue).}
\label{fig:twosample_mle_shift_panels}
\end{figure}

The likelihood ratio statistic is then
$\Lambda = 2 \left[ (\ell_X + \ell_Y) - \ell_{XY} 
\right]$ which has an asymptotic null distribution $\chi_d^2$,
where $df$ is the difference in the number of parameters between the separate and pooled models. 
This apppproach offers a felxible way for testing of differences among models of shape or size-and-shape distributions, and can be applied to both isotropic covariances and more general. For example one can test if not only the means but also the variances are different between the two groups for example. This is something that extends to the current Procrustes based and bootstrap tests which are limited to testing for differences in means only.
We run another simulation study to compare how well the population differences can be detected using the two-sample test based on the MLEs obtained using the HG algorithm. We consider here two secenarios: a mean-shift scenario with constant variance $\Sigma=\sigma^2 \I_{km}$ and a constant mean but variance changing scenario $\sigma^2\to c \sigma^2$.
In particular we generate two samples of size $n_1=150$ and $n_2=250$ from the matrix normal distribution $N(\bmu, \sigma^2 \I_3\otimes \I_k )$ $\sigma=0.4$ with $\bmu$ of 5 landmarks:  
\[
\bmu 
=\frac{\left(\,\operatorname{diag}(1+c,2+c,5+c),\,\mathbf{0}_{3\times 2}\,\right)}{\vnorm{\left(\,\operatorname{diag}(1+c,2+c,5+c),\,\mathbf{0}_{3\times 2}\,\right)}}
\]
and shifts are chosen as $c(0, 0.1, 0.25, 0.5, 0.75, 1)$. We run for 100 times both the MLE test and the procrustes based tests together with that of \cite{PrestonWood2010}  who use some statistics which is not related to the procrustes mean calculations. The rejection rate of the null hypothesis behaves similarly for all the tests: for small and close to zero shifts the rejection rate of the null is close to 0 as it should be and then it increases as we make this shift more pronounced (see left pannel in~Figure~\ref{fig:twosample_mle_shift_panels}). 

In a similar set up but with a common mean fixed to 
:
$
\bmu 
=\frac{\left(\,\operatorname{diag}(1,2,5),\,\mathbf{0}_{3\times 2}\,\right)}{\vnorm{\left(\,\operatorname{diag}(1,2,5),\,\mathbf{0}_{3\times 2}\,\right)}}
$
and with different variance for the second sample rescaled as $\sigma=0.4 c$ we see that our likelihood ratio test seems to pick up the differences in the distributions better than the procrustes based tests. The results are shown in the right pannel of Figure~\ref{fig:twosample_mle_shift_panels} where the rejection rates are plotted against the shift $c$ for our test (pink) versus the procrustes based ones. The results show that our test is more sensitive to differences in variance between the two samples, leading to higher rejection rates for small shifts in variance. We note that these alternatives are designed to detect the shape differences while the variances are assumed the same arross the two groups.  Also the statistics of \cite{PrestonWood2010} seems to perform better than the other alternative tests. We also note that the former test is based on a bootstrap procedure which is computationally more expensive than our likelihood ratio test and assumes additionally reflection invariance as its statistic is constructed on $\frac{\X^\top \X}{\vnorm{\X}^2}=\O^\top \Delta^2 \O$ terms.

\subsection{Modelling Hippocampus data}
In this section we apply the HG algorithm to run a two sample test on the hippocampus data. We use the same data as in \cite{GarciaPortugues2025} where the spherical kernel method is used to illustrate the method of modelling 3d shape data as a product of spherical vectors which start from some skeleton structure referred to as s-reps (\cite{Pizer2013}). The data consists of 168 landmarks for 143 and 34 individuals, where the first 143 are healthy controls and the remaining 34 are patients with mild cognitive impairment. The goal is to compare the shapes differences between the two groups.
The chi-squared test described in the previous results in a value $662.8$ which for the degrees of freedom 498=168*3-6(rotation and location)-1(scale)+1($\sigma$) leads to the practically zero p-value. Hence the differences in the hippocampus shapes between the two groups are statistically significant in the isotropic model assumption. Note that in section 7.2 of \cite{GarciaPortugues2025} the same data is analysed based on the kernel based homogeneity tests. The p-values obtained for various levels of bandwidth choices are consistent in detecting mild shape differences between the two groups, similar to what is also reported in~\cite{Liu2023b}.

\begin{figure}[ht]
\centering
\includegraphics[width=0.8\textwidth]{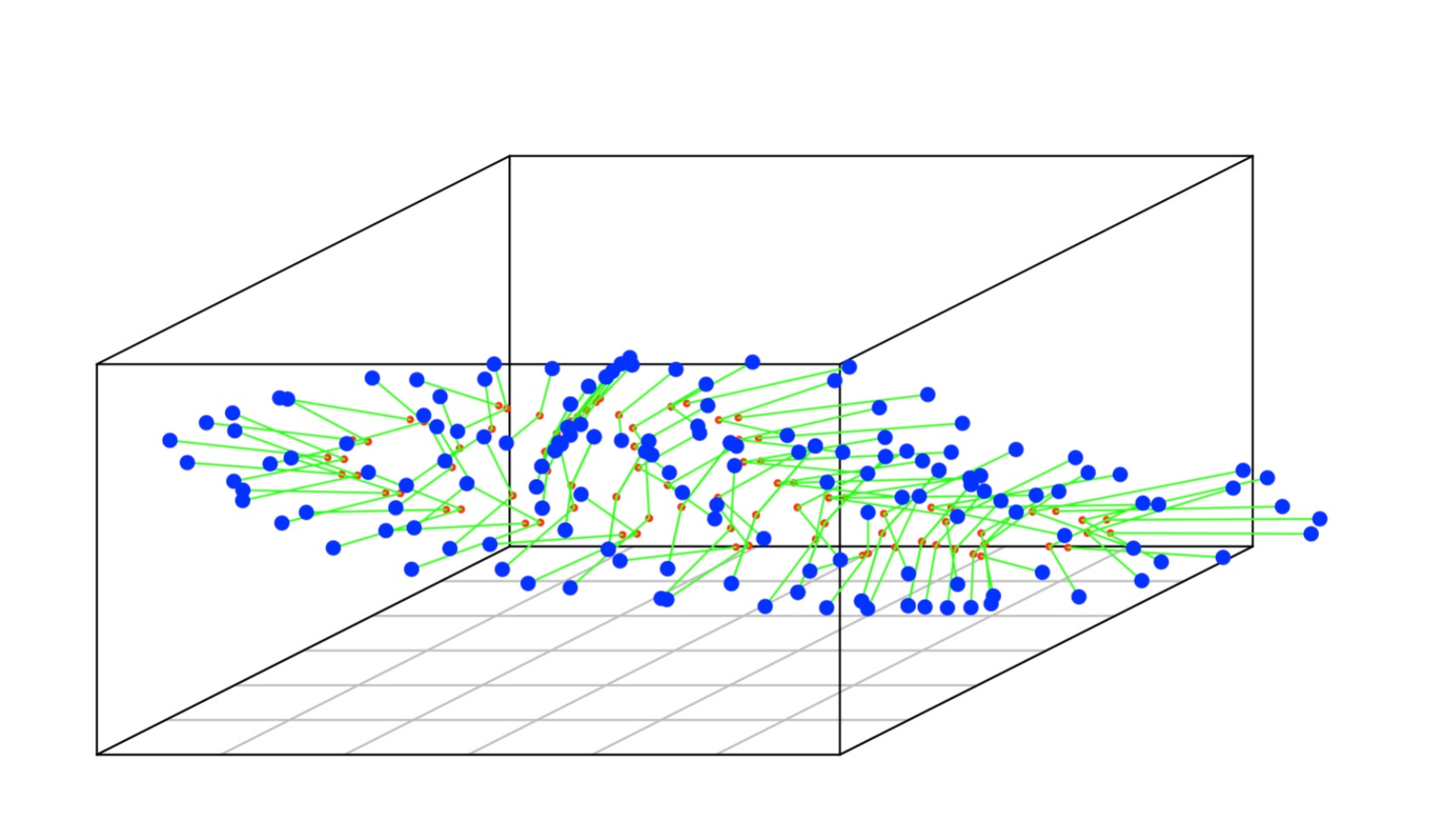}
\caption{Hippocampus data: Blue dots are treated as landmarks emmited from s-reps.}
\label{fig:hippocampus-inserted}
\end{figure}



\subsection{Thoracolumbar spine data}
\label{sec:vertebrae}
 
As a second three-dimensional application we use vertebral geometry derived
from the thoracolumbar spine meshes of \cite{Rasouligandomani2024}, an estimation procedure uas developed in order to evaluate the location of verteabre based on the xray images.  We decided to take as landmarks the centroid of each of the $17$ vertebrae ($k=17$, $m=3$) for each

In this data base the Cobb angle, conventional $10^{\circ}$
threshold for scoliosis, as the grouping variable ($26$ scoliotic, $16$
non-scoliotic patients; median $12.4^{\circ}$, range
$1.4^{\circ}$--$51.0^{\circ}$), and apply the pure-shape likelihood-ratio test
of Section~\ref{sec:two-sample-test}. Fitting the isotropic pure-shape model,
with the normalising constant evaluated by the holonomic gradient method,
gives maximised log-likelihoods of $4405.99$ (scoliotic), $2792.69$
(non-scoliotic) and $7142.62$ (pooled), so $\Lambda = 112.12$ on
$45 = m(k-1) - m(m-1)/2$ degrees of freedom.

\begin{figure}[ht]
\centering
\IfFileExists{vertebrae.pdf}{%
  \includegraphics[width=\textwidth]{vertebrae}%
}{%
  \fbox{\parbox[c][0.28\textheight][c]{0.96\textwidth}{\centering
    \texttt{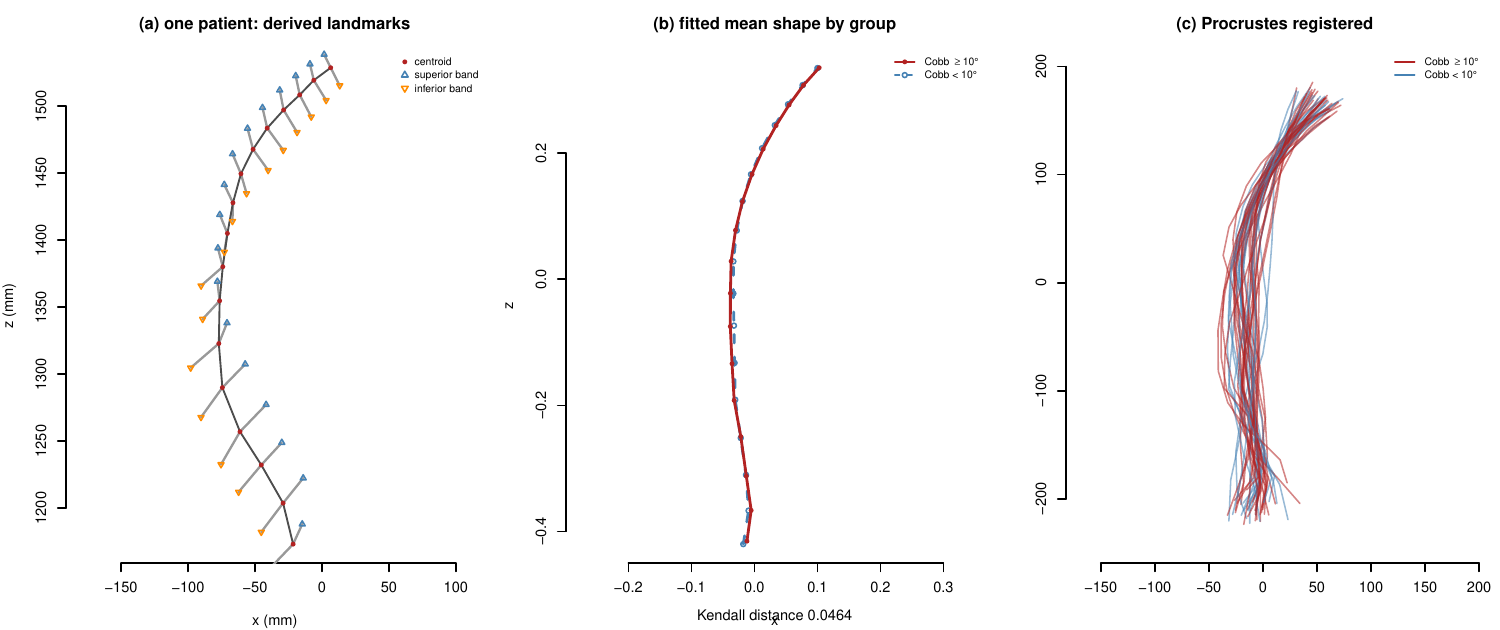 not found}\\[2ex]
    generate it with \texttt{Rscript R/vertebra\_figure.R}}}%
}
\caption{Thoracolumbar spine data, sagittal ($x$--$z$) projection.
(a) One patient: for each of the 17 vertebrae the mesh centroid (filled
circles) is joined to the superior and inferior surface-band points, with the
centroid chain drawn through the spine. (b) The fitted mean shape of each Cobb
group under the isotropic pure-shape model, these being the quantities the
likelihood-ratio test compares; the two are identified only up to rotation and
scale, and are shown in full Procrustes correspondence. (c) The 42 centroid
chains after full Procrustes registration, coloured by Cobb angle group.}
\label{fig:vertebrae}
\end{figure}

The corresponding p-value from $\chi^2_{45}$ is $p = 1.2\times10^{-7}$; if however we instead used the permutation test (99 replicates, resampling the group labels and
refitting) it gives $p = 0.11$ -- hence not extreme evidence for such a difference. This discrepancy is expected as the sample size is not large relative to the number of parameters
($n=42$ against $45$ parameters) and current likelihood ratio tests is counting also for concentration($\sigma$) parameter difference across groups.
Also, Goodall's $F$ statistic ($0.95$, permutation
$p=0.43$) supports the same conclusion. We find no evidence, at this
sample size, that the two Cobb groups differ in mean shape. This is in fact a reasonable result as the Cobb angle is a measure of curvature of the spine in some reference point while we are modelling the shape of the spibal cord to which the body makes certain arrangements to preserve. See for example Figure \ref{fig:vertebrae}(a) where the vertebrae rotate and while the centre (red dots) remain relatively stable. 

\section{Discussion and conclusions}
 
We have developed likelihood-based inference for a three-dimensional pure-shape model obtained from a matrix-normal distribution after removing translation, rotation and scale. The key statistical step is to express the pure-shape likelihood and the conditional moments required by the EM algorithm in terms of the integrated normalising constant $\mathcal{C}^\alpha$ and its derivatives.

For the three-dimensional case, the required derivatives satisfy an eight-dimensional Pfaffian system. The resulting holonomic gradient formulation, together with the recurrence in $\alpha$, provides a practical route to evaluating the likelihood and its derivatives. An important computational feature is that the dimension of this special-function calculation does not increase with the number of landmarks.

The numerical studies illustrate the behaviour of the resulting MLE and likelihood-ratio procedures and compare them with commonly used Procrustes-based methods. The likelihood formulation also permits comparisons of fitted distributions that involve differences in both mean shape and dispersion, rather than restricting attention to mean-shape differences alone.



\bibliographystyle{plainnat}
\bibliography{biblio}

\newpage
\section{Appendix}
\subsection{Proof of Theorem~\ref{theo:cond:exp}}
\label{app:proof:theo:cond:exp}
\begin{proof}
Similar to expectations in the size-and-shape theory (see \cite{Drydenb}) the conditional distributions of $\X$ given the shape variables $\tilde{\Delta} \O$  is diagonalisabe according to the singular value decomposition of the $\A$ term in the statement of the theorem.
Let $\A=\U_1 \bPhi \U_2$ be the singular value decomposition of $\A$ where $\bPhi=diag(\phi_1,...,\phi_m)$ then the conditional distribution of $\X$ given the shape variables $\Delta \O$ can be expressed as
\begin{align*}
E(\X|\Delta \O)&= \int_{\R^+ \times \SO(m)} s \r f_2(s,\r|\xi, \A) (d\r) (ds) \Delta \O= \U_1 \bar{\r} \U_2^\T \Delta \O\\
\end{align*}
where $\bar{\r}$ is diagonal such as
\[
\bar{\r}=\int_{\R^+ \times \SO(m)} s \r f_2(s,\r|\xi, \bPhi) (d\r) (ds)= diag(\nabla_{\bPhi} \log \mathcal{C}_\alpha(\xi, \bPhi))
\quad\]
Similarly for the second moment
\[E(\X^\T\X|\Delta \O)= \int_{\R^+ \times \SO(m)}	 s^2 \O^\T \Delta \r^\T \r \Delta \O f_2(s,\r|\xi, \A) (d\r) (ds)= \kappa \O^\T \Delta^2 \O
\]
where $\kappa$ is a constant that can be evaluated by the definition of $\mathcal{C}_\alpha(\xi, \A)$ as
\[\kappa=\int_{\R^+ \times \SO(m)} s^2 f_2(s,\r|\xi, \A) (d\r) (ds)= -2\frac{\partial \log \mathcal{C}_\alpha(\xi, \A)}{\partial \xi}
\]

Let assume initially the diagonal case $\A=\bPhi=diag(\phi_1,...,\phi_m)$, then from the definition of $\mathcal{C}_\alpha(\xi,\A)$
and changing variable $s=\sqrt{\xi} s'$ in the respective integrals
\[
\mathcal{C}_\alpha(\xi,\bPhi)=\frac{\mathcal{C}_\alpha(1,\tilde{\bPhi})}{\xi^{\frac{\alpha+1}{2}}} \quad \text{where}\quad \tilde{\bPhi}=\frac{\bPhi}{\sqrt{\xi}}
\]
and so $\frac{\partial \tilde{\bPhi} }{\partial \bPhi}=\frac{1}{\sqrt{\xi}} I$ implies
\[
\nabla_{\bPhi} \log \mathcal{C}_\alpha (\xi, \bPhi)= \frac{1}{\sqrt{\xi}} \nabla_{\tilde{\bPhi}} \log \mathcal{C}_\alpha(1, \tilde{\bPhi})
\]
and
\[
\nabla_\xi \log \mathcal{C}_\alpha (\xi, \bPhi)= -\frac{\alpha+1}{2\xi}+\sum_{i=1}^m \nabla_{\tilde{\bPhi}_i} \log  \mathcal{C}_\alpha(1, \tilde{\bPhi}) \frac{\partial (\Phi_i/\sqrt{\xi})}{\partial \xi}= -\frac{\alpha+1}{2\xi}-\frac{1}{2\xi \sqrt{\xi}} \sum_{i=1}^m \Phi_i \nabla_{\tilde{\bPhi}_i} \log \mathcal{C}_\alpha(1, \tilde{\bPhi})
\]
\end{proof}

\subsection{Proof of Corollary~\ref{cor:iso}}
\label{app:proof:cor:iso}
\begin{proof}
If in particular $\bSigma=I$ then $\xi=\vnorm{\Delta}^2=1$, so $\tilde{\bPhi}=\bPhi$ for  $\A=\bmu^\T \O \Delta=\U_1 \bPhi \U_2^\T$ and Theorem~\ref{theo:cond:exp} implies
\[
\frac{f_1(\O, \Delta;\bmu,\bSigma=I)}{D(\Delta) (2 \pi)^{km/2}}=\exp\left\{  -\frac{\bmu^\T \bmu}{2} \right\} \mathcal{C}_\alpha(1, \bPhi)
\]
\[
E(\X|\Delta, \O)=\U_1 diag( \nabla_{\bPhi} \mathcal{C}_\alpha(1,\bPhi)) \U_2 \Delta \O
\]
and the $\kappa$ term in $E(\X^\T \X|\Delta, \O)$ is
\[
\kappa=(\alpha+1) +\sum_{i=1}^m \Phi_i \nabla_{\Phi_i} \log \mathcal{C}_\alpha(1, \bPhi)
\]
Note that from the definition of $C(\xi,\A)$ and changing variable $s=\sqrt{\xi} s'$ in the respective integrals
\[
C(\xi,\A)=\frac{C(1,\A/\sqrt{\xi})}{\xi^{\frac{km}{2}}}= \frac{f_1(\O, \Delta;\bmu,\bSigma=I)}{D(\Delta) (2 \pi)^{km/2}} \exp\left\{  \frac{\bmu^\T \bmu}{2} \right\}
\]
as a result
\[
\frac{f_1(\O,\Delta;\bmu,\bSigma)}{D(\Delta) (2 \pi)^{km/2}}=|\bSigma|^{-m/2} \exp\left\{  -\frac{(\bmu^\T \bSigma^{-1} \bmu)}{2} \right\} \frac{C(1,\A/\sqrt{\xi})}{\xi^{\frac{km}{2}}}= |\bSigma|^{-m/2} \exp\left\{  -\frac{(\bmu^\T \bSigma^{-1} \bmu)}{2} \right\} \frac{C(1,\A/\sqrt{\xi})}{\xi^{\frac{km}{2}}}
\]

and for diagonal case $\A=diag(\bphi)=\bPhi$
\[
\nabla_{\bPhi} \log C(1, \bPhi/\sqrt{\xi})=\nabla_{\tilde{\bPhi}} \log C(1, \tilde{\bPhi})/\sqrt{\xi} \quad \tilde{\bPhi}=\bPhi/\sqrt{\xi}
\]
\end{proof}

\subsection{Proof of Lemma~\ref{lemma:concave}}
\label{app:proof:lemma:concave}
\begin{proof}
Note that without loss of generality one can take $\sigma=1$. From Theorem~\ref{theo:main} and modulo some constant, the likelihood function can be expressed using the equation~\eqref{eqn:f1}:
\[
\log L(\kb{\bmu})= - \frac{1}{2}\sum_{i=1}^n \kb{\bmu}^\T \kb{\bmu}+\sum_{i=1}^n \log \mathcal{C}_\alpha(1, \A_i)	\quad \A_i=\Delta \O \kb{\mu}^\top
\]
Assuming that we have a smooth local likelihood function in neighbourhood $\mathcal{U}$ and hence taking the second order derivative of the full likelihood function~\eqref{eq:full:lik} with respect to $\kb{\bmu}$ and then integrating with respect to missing data $s$ and $\r$, we have
\[\nabla^2_{\kb{\bmu}} \log L(\kb{\bmu})= -n \I_{mk}+\sum_{i=1}^n \nabla^2_{\kb{\bmu}} \log \mathcal{C}_\alpha(1, \A_i)
\]

From the definition of $\mathcal{C}_\alpha(1, \A)$ in \eqref{Key:eqn} it follows the second order derivative of $\log \mathcal{C}_\alpha(1, \A)$ with respect to $\kb{\bmu}$ is in fact the variance of the conditional distribution of $\X$ given the shape variables $\Delta \O$:
\[
var(\X|\Delta \O)=\int s^2 \text{Vec}(\r \Delta \O) \text{Vec}(\r \Delta \O)^\top f_2(s, \r|\xi, A) (d\r) (ds)-\kbm{\eta} \kbm{\eta}^\top  \quad 
\]
where $\kbm{\eta}=\int s vec(\r \Delta \O) f_2(s,\r|\xi, A) (d\r) (ds)=E(\X|\Delta \O)$. Hence for the log likelihood function for a set of point observations $\{\Delta_i \O_i\}_{i=1}^n$ to be log-concave it is sufficient that the following condition holds	
\[
\frac{1}{n}\sum_{i=1}^{n}Var(\X_i|\Delta_i \O_i,\kb{\bmu})\le \I_{km}\quad \kb{\bmu}\in \mathcal{U}
\]
Hence the non-positive definiteness of $\nabla^2_{\kb{\bmu}} \log \mathcal{C}_\alpha(1, \A)$ derives from to the condition stated in the lemma.
\end{proof}

\subsection{Proof of Lemma~\ref{lemma:sum:partial}}
\begin{proof}	
The target here is to exactly evaluate this integral of the form:
\[
\mathcal{C}^\alpha(\btheta)=\int_{R^+} s^\alpha e^{-\frac{s^2}{2}} c(s \btheta)ds
\]
Write 
as in \cite{Kume2018}  

\[
g(s\btheta)=c(\frac{\partial c(s \btheta)}{\partial s \theta_1},\frac{\partial c( s\btheta) }{\partial s \theta_2},\frac{\partial c( s\btheta) }{\partial s \theta_3},\frac{\partial c( s\btheta) }{\partial s \theta_4})
\] 

Based on the equations 11 and 12 there  we have that for $i \ne j$
\[
\frac{\partial g(s\btheta)_j }{\partial s \theta_i }= \partial_i g_j=\frac{g_j -g_i }{2 s(\theta_j-\theta_i)}
\]
Similarly for $i=j$ we have that $\frac{\partial {g}(\btheta)_i }{\partial s \theta_i }= {g}_i-\sum_{i\ne k} \frac{{g}_i-{g}_k}{2s(\theta_i-\theta_k)}$ 
Now
\[
\mathcal{G}^{\alpha}_i=\frac{\partial \mathcal{C}^\alpha(\btheta)}{\theta_i}=\int_{R^+} s^{\alpha+1} e^{-\frac{s^2}{2}} g_i ds
\]
and since $\sum g_i=c(s\btheta)$  it follows that
\begin{equation}
\sum_{i=1}^p \mathcal{G}^{\alpha}_i=\mathcal{C}^{\alpha+1}(\btheta)	
\label{eqn:sum:partial1}
\end{equation}
 while
\begin{equation}
\partial_j\mathcal{G}^{\alpha}_i=\int_{R^+} s^{\alpha+2} e^{-\frac{s^2}{2}} \frac{\partial g_i}{\partial (s \theta_j)} ds=\int_{R^+} s^{\alpha+1} e^{-\frac{s^2}{2}} \frac{{g}_i -{g}_j }{2(\theta_i-\theta_j)}
=\frac{{\mathcal{G}^{\alpha}_i} -\mathcal{G}^{\alpha}_j }{2(\theta_i-\theta_j)} \quad i\ne j
\end{equation}
\begin{align*}
\partial_i\mathcal{G}^{\alpha}_i&=\int_{R^+} s^{\alpha+2} e^{-\frac{s^2}{2}} \left({g}_i-\sum_{i\ne k} \frac{{g}_i-{g}_k}{2s(\theta_i-\theta_k)}\right) ds\\
&=\int_{R^+} s^{\alpha+2} e^{-\frac{s^2}{2}}{g}_i ds-\sum_{i\ne k}\int_{R^+} s^{\alpha+1} e^{-\frac{s^2}{2}} \frac{{g}_i-{g}_k}{2(\theta_i-\theta_k)} ds\\
&=\int_{R^+} s^{\alpha+2} e^{-\frac{s^2}{2}}{g}_i ds-\sum_{i\ne k}\frac{\mathcal{G}^{\alpha}_i-\mathcal{G}^{\alpha}_k}{2(\theta_i-\theta_k)}\quad i=j
\end{align*}
We notice that $\sum_{i=1}^p \int_{R^+} s^{\alpha+2} e^{-\frac{s^2}{2}}{g}_i ds =  \int_{R^+} s^{\alpha+2} e^{-\frac{s^2}{2}} \sum_{i=1}^4 {g}_i ds=\mathcal{C}^{\alpha+2}(\btheta)$. Therefore
\begin{equation}
\sum_{i=i} \partial_i\mathcal{G}_i=\mathcal{C}^{\alpha+2}(\btheta)-\sum_{i=1}\sum_{i\ne k}\frac{\mathcal{G}_i-\mathcal{G}_k}{2(\theta_i-\theta_k)}
\end{equation}

Using the integration by parts $du=s^{\alpha}$ and $v=e^{-s^2/2}c(s \btheta)$
\begin{align*}
\mathcal{C}^\alpha(\btheta)&=\int_{R^+} s^\alpha e^{-\frac{s^2}{2}} c(s \btheta)ds\\ 
&=- \int_{R^+} \frac{s^{\alpha+1}}{\alpha+1} e^{\frac{-s^2}{2}}\left( -s c(s \btheta) +\sum_{i=1}^4\theta_i g_i\right)  ds\\
&= \int_{R^+} \frac{s^{\alpha+2}}{\alpha+1} c(s \btheta) e^{\frac{-s^2}{2}} ds- \sum_{i=1}^4\theta_i  \int_{R^+} \frac{s^{\alpha+1}}{\alpha+1} e^{\frac{-s^2}{2}} g_i  ds\\
&= \frac{\mathcal{C}^{\alpha+2}(\btheta)}{\alpha+1}-\frac{1}{\alpha+1}\sum_{i=1}^4\theta_i \mathcal{G}_i
\end{align*}
This together with (2) implies 
\begin{equation}
({\alpha+1})\mathcal{C}^\alpha(\btheta)=\mathcal{C}^{\alpha+2}(\btheta)-\sum_{i=1}^p\theta_i \mathcal{G}_i
=\sum_{i=j} \partial_i\mathcal{G}_i+\sum_{i=1}\sum_{i\ne k}\frac{\mathcal{G}_i-\mathcal{G}_k}{2(\theta_i-\theta_k)} -\sum_{i=1}^p\theta_i \mathcal{G}_i
\label{eqn:sum:partial:2:1}
\end{equation}
or 
\[
({\alpha+1})\mathcal{C}^\alpha(\btheta)=\mathcal{C}^{\alpha+2}(\btheta)-\sum_{i=1}^p\theta_i \mathcal{G}_i
=\sum_{i=j} \partial_i\mathcal{G}_i+\sum_{i=1}\sum_{i\ne k}\frac{\mathcal{G}_i-\mathcal{G}_k}{2(\theta_i-\theta_k)} -\sum_{i=1}^p\theta_i \mathcal{G}_i
\]
By notincing that
\[
 \sum_{i=1}\sum_{i\ne k}\frac{\mathcal{G}_i-\mathcal{G}_k}{2(\theta_i-\theta_k)}=
 \sum_{i=1}^{p} \left(\sum_{i\ne j=1}^{p}\frac{1}{\theta_i-\theta_j}\right)\mathcal{G}_i
 \]
the final expression follows.
\end{proof}

\subsection{Proof of Lemma~\ref{lemma:partial:derivatives}}
\proof
In the first case $i\ne j \ne k \ne i $ we can use relation (1) so that
\[
\mathcal{G}_{i j k}=\frac{\partial \frac{\mathcal{G}_i -\mathcal{G}_j}{2(\theta_i-\theta_j)}}{\partial\theta_k}=
\frac{\mathcal{G}_{ik} -\mathcal{G}_{jk}}{2(\theta_i-\theta_j)}=\frac{\frac{\mathcal{G}_i -\mathcal{G}_k}{2(\theta_i-\theta_k)} -\frac{\mathcal{G}_j -\mathcal{G}_k}{2(\theta_j-\theta_k)}}{2(\theta_i-\theta_j)}=\frac{\mathcal{G}_i}{4(\theta_i-\theta_j)(\theta_i-\theta_k)}+\frac{\mathcal{G}_j}{4(\theta_j-\theta_i)(\theta_j-\theta_k)}+\frac{\mathcal{G}_k}{4(\theta_k-\theta_i)(\theta_k-\theta_j}
\]
If $i\ne j=k\ne i$ 
\[
\mathcal{G}_{i j j}=\frac{\partial \frac{\mathcal{G}_i -\mathcal{G}_j}{2(\theta_i-\theta_j)}}{\partial\theta_j}=
\frac{\mathcal{G}_{ij} -\mathcal{G}_{jj}}{2(\theta_i-\theta_j)}+\frac{\mathcal{G}_{i} -\mathcal{G}_{j}}{2(\theta_i-\theta_j)^2} =
\frac{\frac{\mathcal{G}_i -\mathcal{G}_j}{2(\theta_i-\theta_j)} -\mathcal{G}_{jj}}{2(\theta_i-\theta_j)}+\frac{\mathcal{G}_{i} -\mathcal{G}_{j}}{2(\theta_i-\theta_j)^2} =
\frac{3}{4}\frac{\mathcal{G}_i-\mathcal{G}_j}{(\theta_i-\theta_j)^2}
-\frac{\mathcal{G}_{jj}}{2(\theta_i-\theta_j)}
\]
In order to obtain the third case we notice from ... 
$$
\mathcal{G}_{ii}=({\alpha+1})\mathcal{C}^\alpha(\btheta)-\sum_{j \ne i}\mathcal{G}_{jj} -\sum_{j=1}^p\beta_j \mathcal{G}_j
$$
where $\beta_j=-\theta_j+\sum_{k=1
\\ k\ne j}^{p}\frac{1}{(\theta_j-\theta_k)}$.
Differentiating then with respect to $\theta_i$ gives:
\[
\mathcal{G}_{iii} = (\alpha+1)\mathcal{G}_i - \sum_{j \ne i} \mathcal{G}_{ijj} - \sum_{j=1}^p  \frac{\partial \beta_j}{\partial \theta_i} \mathcal{G}_{j}  - \sum_{j=1}^p \beta_j \mathcal{G}_{ij}
\].
We now use the facts
\[
\mathcal{G}_{ijj}=\frac{1}{2(\theta_j-\theta_i)}\mathcal{G}_{jj} -\frac{3}{4(\theta_j-\theta_i)^2} G_j +\frac{3}{4(\theta_j-\theta_i)^2} G_i
\]
and   
\[
G_{ij}=\frac{1}{2(\theta_i-\theta_j)}\mathcal{G}_{i} +\frac{1}{2(\theta_j-\theta_i)}\mathcal{G}_{j} 
\]
to rewrite the above expression as
\begin{align*}
\mathcal{G}_{iii} = (\alpha+1)\mathcal{G}_i &- \sum_{j \ne i} \left(\frac{1}{2(\theta_j-\theta_i)}\mathcal{G}_{jj} -\frac{3}{4(\theta_j-\theta_i)^2} G_j +\frac{3}{4(\theta_j-\theta_i)^2} G_i
\right) - \sum_{j=1}^p  \frac{\partial \beta_j}{\partial \theta_i} \mathcal{G}_{j}\\  
 & \hskip 0.5truein -\sum_{j\ne i}^p \left( \frac{\beta_j}{2(\theta_i-\theta_j)} \mathcal{G}_{i} +\frac{\beta_j}{2(\theta_j-\theta_i)}\mathcal{G}_{j} \right) -\beta_i \mathcal{G}_{ii}
\end{align*}
or rearranging the terms we have
\begin{eqnarray*}
\mathcal{G}_{iii} &=& \left(\alpha+1 - \sum_{j \ne i}^p \left( \frac{\beta_j}{2(\theta_i - \theta_j)} + \frac{3}{4(\theta_i - \theta_j)^2} \right) - \frac{\partial \beta_i}{\partial \theta_i} \right) \mathcal{G}_i \\
&+&  \sum_{j \ne i}^p \left( \frac{3}{4(\theta_j - \theta_i)^2} - \frac{\partial \beta_j}{\partial \theta_i} - \frac{\beta_j}{2(\theta_j - \theta_i)} \right) \mathcal{G}_j \\
&-& \sum_{j \ne i}^p \frac{1}{2(\theta_j - \theta_i)} \mathcal{G}_{jj} - \beta_i \mathcal{G}_{ii}
\end{eqnarray*}
while $$ \beta_i=-\theta_i+\sum_{k=1, k \ne i}^{p}\frac{1}{(\theta_i-\theta_k)}\quad \text{and} \quad \frac{\partial \beta_j}{\partial \theta_i} =
\begin{cases}
\frac{1}{(\theta_i-\theta_j)^2}, & i \ne j \\
-1-\sum_{i\ne k=1}^{p} \frac{1}{(\theta_i-\theta_k)^2}, & i = j
\end{cases}
$$

Alternatively, we can use the expression for $\mathcal{G}_{iii}$ from \eqref{eqn:sum:partial:2} to obtain
\eqref{eqn:sum:partial:2:1}
$$
\mathcal{G}_{ii}=({\alpha+1})\mathcal{C}^\alpha(\btheta)-\sum_{r\ne i} \mathcal{G}_{rr}-\sum_{r=1}\sum_{r\ne m}\mathcal{G}_{rm} +\sum_{m=1}^p\theta_m \mathcal{G}_m
$$
and , we can express $\mathcal{G}_{iii}$ in terms of the previously calculated
differentiating this with respect to $\theta_i$ we obtain $\mathcal{G}_{iii}$:
$$
\mathcal{G}_{iii}=({\alpha+1})\mathcal{G}_{i}-\sum_{r\ne i} \mathcal{G}_{irr}-\sum_{r=1}\sum_{r\ne m}\mathcal{G}_{irm} +\sum_{m=1}^p\theta_m \mathcal{G}_{im}+\mathcal{G}_{i}
$$
while the
expressions on the right involve already calculated terms.
\endproof

\subsection{Proof of Lemma~\ref{lemma:log:transformed}}
\begin{proof} 
Note that 
$\mathcal{C}^{\alpha}=\frac{1}{\alpha+1}\left( \sum_{i=1}^p \mathcal{K^{\alpha}}_{i+p}+\sum_{i=1}^{p} \beta_i \mathcal{K^{\alpha}}_i\right)$ with $\beta_i$ as in Lemma~\ref{lemma:sum:partial}:
$
\beta_i=-\theta_i+\sum_{k=1}^{p}\frac{1}{2(\theta_i-\theta_k)} 
$
i.e.
\[
\exp(\mathcal{M^{\alpha}}_{1})(\alpha+1)=\sum_{i=1}^p \mathcal{M^{\alpha}}_{1+i+p}+\sum_{i=1}^{p} \left(-\theta_i+\sum_{k=1}^{p}\frac{1}{2(\theta_i-\theta_k)}\right) \mathcal{M^{\alpha}}_{1+i}
\]
now for the first entry on $\mathcal{M}_{1}=\log(\mathcal{C}^{\alpha})$
\[
\frac{d \log(\mathcal{C}^{\alpha})}{d\tau}= \sum_{i=1}^{p} \frac{d \bar{\btheta}_i(\tau)}{d\tau} \frac{\partial \mathcal{C}^\alpha(\bar{\btheta}(\tau))}{\partial \bar{\btheta}_i}\frac{1}{\mathcal{C}^{\alpha}(\bar{\btheta}(\tau))} = \sum_{i=1}^{p} \frac{d \bar{\btheta}_i(\tau)}{d\tau} \mathcal{M}_{1+i}^\alpha(\bar{\btheta}(\tau))
\]
for the other entries $\mathcal{M}_{-1} $ we have
\[
\frac{d \mathcal{M}_{-1} (\bar{\btheta}(\tau))}{d\tau} =
\left(
\frac{1}{\mathcal{C}^{\alpha}(\bar{\btheta}(\tau))} \sum_{i=1}^{p} \frac{d \bar{\btheta}_i(\tau)}{d\tau} \Pf_i(\bar{\btheta}(\tau)) \mathcal{K}^{\alpha}(\bar{\btheta}(\tau))
- \frac{1}{\mathcal{C}^{\alpha}(\bar{\btheta}(\tau))^2} \left( \sum_{i=1}^{p} \frac{d \bar{\btheta}_i(\tau)}{d\tau} \mathcal{G}_i^{\alpha}(\bar{\btheta}(\tau)) \right) \mathcal{K}^{\alpha}(\bar{\btheta}(\tau))
\right)
\]
where \(\mathcal{K}^{\alpha}(\bar{\btheta}(\tau))\) is the vector of derivatives, \(\Pf_i(\bar{\btheta}(\tau))\) are the Pfaffian matrices, and \(\mathcal{G}_i^{\alpha}(\bar{\btheta}(\tau))\) are the first derivatives of \(\mathcal{C}^{\alpha}\) with respect to \(\theta_i\). Note that the first term  and second terms within the bracket above are
\[
\sum_{i=1}^{p} \frac{d \bar{\btheta}_i(\tau)}{d\tau} \Pf_i(\bar{\btheta}(\tau)) \mathcal{M}_{-1} (\bar{\btheta}(\tau))
\quad \text{and}\quad 
-  \left( \sum_{i=1}^{p} \frac{d \bar{\btheta}_i(\tau)}{d\tau} \mathcal{M}_{1+i}^{\alpha}(\bar{\btheta}(\tau)) \right) \circ \mathcal{M}_{-1}^{\alpha}(\bar{\btheta}(\tau))
\]
respectively, therefore the full derivative vector is 
\begin{align*}
&\frac{d \mathcal{M}(\bar{\btheta}(\tau))}{d\tau} \\
&= \left( \sum_{i=1}^{p} \frac{d \bar{\btheta}_i(\tau)}{d\tau} \mathcal{M}_{1+i}^{\alpha}(\bar{\btheta}(\tau)), \sum_{i=1}^{p} \frac{d \bar{\btheta}_i(\tau)}{d\tau} \Pf_i(\bar{\btheta}(\tau)) \mathcal{M}_{-1}^{\alpha}(\bar{\btheta}(\tau)) -  \left( \sum_{i=1}^{p} \frac{d \bar{\btheta}_i(\tau)}{d\tau} \mathcal{M}_{1+i}^{\alpha}(\bar{\btheta}(\tau)) \right) \circ \mathcal{M}_{-1}^{\alpha}(\bar{\btheta}(\tau))\right)
\end{align*}
where $\circ$ denotes the Hadamard (elementwise) product of vectors.
	
\end{proof}

\subsection{Proof of Lemma~\ref{lemma:3}}

\begin{proof}

 Note that since 
\[
c(\btheta) = \int _{\mathcal{S}^p}\exp\left( \sum_{i=1}^{p} \theta_i x_i^2 \right) d(x).
\]
\[
c(s \btheta) = \int _{\mathcal{S}^p}\exp\left( s \sum_{i=1}^{p} \theta_i x_i^2 \right) d(x)=\sum_{k=0}^{\infty} \frac{1}{k!} \int _{\mathcal{S}^p} \left( s \sum_{i=1}^{p}  \theta_i x_i^2 \right)^k d(x)=
\sum_{k=0}^{\infty} \frac{s^k}{k!}  \mathbb{E}[(\btheta^\T \kb{v})^k]
\]
where $x=\kb{v}\kb{\alpha}$ and $d(x)=d\kb{v}d\kb{\alpha}$ where $\kb{v}\sim \text{Dir}(1/2,1/2,1/2,1/2)$ and $\kb{\alpha} \sim \{-1,1\}^p$.
where $d(x)$ is the Haar measure on $\mathcal{S}^{p-1}$ the sphere of dimension $p-1$ embedded in $\R^p$.
We are now interested in evaluating for $p=4$ case and various $k$ the follwing expectations
\[
\mathbb{E}
\left[ (\btheta^\T \kb{v})^k \right] = \int (\btheta^\T \kb{v})^k \cdot f
(\kb{v}) \, d\kb{v}
\]
 where \( \btheta \in \mathbb{R}^4 \), \( \kb{v} = (v_1, v_2, v_3, v_4) \sim \text{Dir}(\frac{1}{2}, \frac{1}{2}, \frac{1}{2}, \frac{1}{2}) \).

As \( \kb{v} \sim \text{Dir}(\alpha_1, \dots, \alpha_4) \) with \( \alpha_i = \frac{1}{2} \), the density is
\[
f(\kb{v}) = \frac{\Gamma\left(\sum_{i=1}^4 \alpha_i\right)}{\prod_{i=1}^4 \Gamma(\alpha_i)} \cdot \prod_{i=1}^4 v_i^{\alpha_i - 1}
= \frac{\Gamma(2)}{\Gamma(1/2)^4} \cdot \prod_{i=1}^4 v_i^{-1/2}.
\]

Therefore
\[
\mathbb{E}[(\btheta^\T \kb{v})^k] = \sum_{|\mathbf{r}| = k} \binom{k}{r_1, \dots, r_4} \btheta^{\mathbf{r}} \cdot 
\frac{\Gamma\left(\sum_{i=1}^4 \alpha_i\right)}{\Gamma\left(\sum_{i=1}^4 \alpha_i + k\right)} \cdot
\prod_{i=1}^4 \frac{\Gamma(\alpha_i + r_i)}{\Gamma(\alpha_i)},
\]
where \( \mathbf{r} = (r_1, \dots, r_4) \in \mathbb{N}^4 \) is a multi-index such that \( \sum r_i = k \), and \( \btheta^{\mathbf{r}} = \prod_{i=1}^4 \theta_i^{r_i} \).

In our case,  \( \alpha_i = \frac{1}{2} \), and \( \sum \alpha_i = 2 \). So:
\[
\mathbb{E}[(\btheta^\T V)^k] = \sum_{r_1 + \dots + r_4 = k} \binom{k}{r_1, \dots, r_4} \theta_1^{r_1} \cdots \theta_4^{r_4}
\cdot \frac{\Gamma(2)}{\Gamma(2 + k)} \cdot \prod_{i=1}^4 \frac{\Gamma(\tfrac{1}{2} + r_i)}{\Gamma(\tfrac{1}{2})}.
\]

This gives the exact closed-form expression for \( \mathbb{E}[(\btheta^\T V)^k] \) when \( V \sim \text{Dir}(\frac{1}{2}, \frac{1}{2}, \frac{1}{2}, \frac{1}{2}) \).
Since
\[
\int_0^\infty e^{-s^2/2} s^\alpha \, ds = 2^{\alpha/2} \Gamma\left( \frac{\alpha + 1}{2} \right)
\]
the Taylor expansion for $\mathcal{C}^\alpha(\btheta)$ is
\begin{align*}
\mathcal{C}^\alpha(\btheta) &= \int_0^\infty e^{-s^2/2} s^\alpha c(s \btheta)\, ds\\
&=\sum_{k=0}^{\infty} \frac{2^{\alpha/2+k/2}}{k!} \Gamma\left( \frac{\alpha +k+ 1}{2} \right)\sum_{r_1 + \dots + r_4 = k} \binom{k}{r_1, \dots, r_4} \theta_1^{r_1} \cdots \theta_4^{r_4}
\cdot \frac{\Gamma(2)}{\Gamma(2 + k)} \cdot \prod_{i=1}^4 \frac{\Gamma(\tfrac{1}{2} + r_i)}{\Gamma(\tfrac{1}{2})}.
\end{align*}
The result follows by expanding \( c(s\btheta) \) as a power series and integrating termwise using the moment formula for the Dirichlet distribution and the standard gamma integral.
The partial derivative of \( \mathcal{C}^\alpha(\btheta) \) with respect to some \( \theta_i \) is given by
\[
\frac{\partial \mathcal{C}^\alpha(\btheta)}{\partial \theta_i} = \sum_{k=0}^{\infty} \frac{2^{\alpha/2 + k/2}}{k!} \Gamma\left( \frac{\alpha + k + 1}{2} \right)
\sum_{r_1 + \dots + r_4 = k} \binom{k}{r_1, \dots, r_4} \theta_1^{r_1} \cdots \theta_4^{r_4}
\cdot \frac{\Gamma(2)}{\Gamma(2 + k)} \cdot \prod_{j=1}^4 \frac{\Gamma(\tfrac{1}{2} + r_j)}{\Gamma(\tfrac{1}{2})}
\cdot \frac{r_i}{\theta_i}.
\]
That is, for each term in the sum, multiply by \( r_i/\theta_i \) if \( r_i > 0 \), otherwise the term is zero.

The second derivative of \( \mathcal{C}^\alpha(\btheta) \) with respect to \( \theta_i \) is:

\begin{align*}
&\frac{\partial^2 \mathcal{C}^\alpha(\btheta)}{\partial^2 \theta_i}\\
&= \sum_{k=0}^{\infty} \frac{2^{\alpha/2 + k/2}}{k!} \Gamma\left( \frac{\alpha + k + 1}{2} \right)
\sum_{r_1 + \dots + r_4 = k} \binom{k}{r_1, \dots, r_4} \theta_1^{r_1} \cdots \theta_4^{r_4}
\cdot \frac{\Gamma(2)}{\Gamma(2 + k)} \cdot \prod_{j=1}^4 \frac{\Gamma(\tfrac{1}{2} + r_j)}{\Gamma(\tfrac{1}{2})}
\cdot \frac{r_i (r_i - 1)}{\theta_i^2}
\end{align*}
That is for each term in the sum we multiply by \( r_i (r_1 - 1)/\theta_i^2 \) if \( r_i \geq 2 \), otherwise the term is zero.
\end{proof}
\end{document}